\documentclass[journal]{IEEEtran}
\usepackage[T1]{fontenc}
\usepackage{amsmath,amssymb}
\usepackage{pifont}
\usepackage{graphicx}
\usepackage{booktabs}
\usepackage{array}
\usepackage{enumitem}
\usepackage{cite}
\usepackage{algorithm}
\usepackage{algpseudocode}
\usepackage{acronym}
\usepackage{stfloats}
\usepackage[hidelinks]{hyperref}
\usepackage{orcidlink}

\newcommand{\method}{BitAllot}
\graphicspath{{figures/}}

\begin{document}
\bstctlcite{IEEEexample:BSTcontrol}
\acrodef{PE}{processing element}
\acrodef{MAC}{multiply-accumulate}
\acrodef{PoT}{power-of-two}
\acrodef{PTQ}{post-training quantization}
\acrodef{QAT}{quantization-aware training}
\acrodef{SAIF}{Switching Activity Interchange Format}
\acrodef{DNN}{deep neural network}
\acrodef{SIMD}{single-instruction multiple-data}
\acrodef{MLP}{multilayer perceptron}

\title{\method{}: Output-Aware Bit Allotment for Efficient Bit-Serial DNN Acceleration}
\author{Ang~Li\orcidlink{0000-0003-3615-6755}
        and~Chang~Gao\orcidlink{0000-0002-3284-4078}%
\thanks{The authors are with the Department of Microelectronics, Delft University of Technology, Delft, The Netherlands (e-mail: ang.li@tudelft.nl; chang.gao@tudelft.nl). \textit{(Corresponding author: Chang Gao.)}}%
}
\markboth{}{\method{}}
\maketitle

\begin{abstract}
Bit-serial accelerators exploit the bit-level sparsity of quantized weights in deep neural networks by skipping zero-bit computations. However, irregular non-zero bit counts cause workload imbalance across a \ac{PE} array and limit speed-up. To balance the workload, prior work bounds the number of power-of-two terms, but typically either prunes terms regardless of their effect on the output or relies on costly retraining. We propose \method{}, an algorithm-hardware co-design that allots a shared budget of terms within each weight group. Without retraining, \method{} selects terms to minimize layer output error and completes within minutes on a single GPU. Its bit-serial accelerator accepts the budget as a run-time parameter, with all \acp{PE} spending the same number of cycles on every group. Experimental results show that \method{} speeds up zero-bit-skipping bit-serial execution by 2.4$\times$ to 3.2$\times$ with at most 1 percentage point of accuracy loss. A 12\,nm post-layout implementation achieves 14.1\,TOPS/W and 1352\,GOPS/mm$^2$ at 0.70\,V and 600\,MHz, 1.2$\times$ to 7.8$\times$ and 1.2$\times$ to 13.1$\times$ those of state-of-the-art bit-serial accelerators, respectively.
\end{abstract}

\acresetall

\section{Introduction}
\label{sec:intro}

Deploying modern \acp{DNN}, from convolutional networks to vision transformers~\cite{he2016resnet,liu2022convnext,dosovitskiy2021vit,touvron2021deit}, on resource-constrained edge platforms requires specialized accelerators that meet tight energy and area budgets~\cite{shi2024bitwave,wang2024bsvit,jeong2026hstlq}. Quantization to integers is common practice for deployment, as it reduces the memory footprint of the model and the cost of each operation while retaining its accuracy~\cite{kung2020termquant,yao2021hawqv3}. However, a bit-parallel multiplier processes every weight bit and spends the same cycles and energy regardless of value, even on zero bits that contribute nothing to the output.

Bit-serial accelerators turn this redundancy into speed. A bit-serial \ac{PE} replaces the multiplier with a simpler datapath that processes an operand one bit per cycle, with a cycle count that scales with the bit width of the operand~\cite{judd2016stripes}. Zero-bit-skipping designs further reduce the cycle count by processing only the non-zero bits~\cite{albericio2017pragmatic}. Such a design encodes each non-zero bit of a weight as a \ac{PoT} term and applies one term per cycle with a shifter and an adder. The cost of a weight is then its term count, and each zero bit that the \ac{PE} skips saves a cycle.

\begin{figure}[!t]
\centering
\includegraphics[width=\columnwidth]{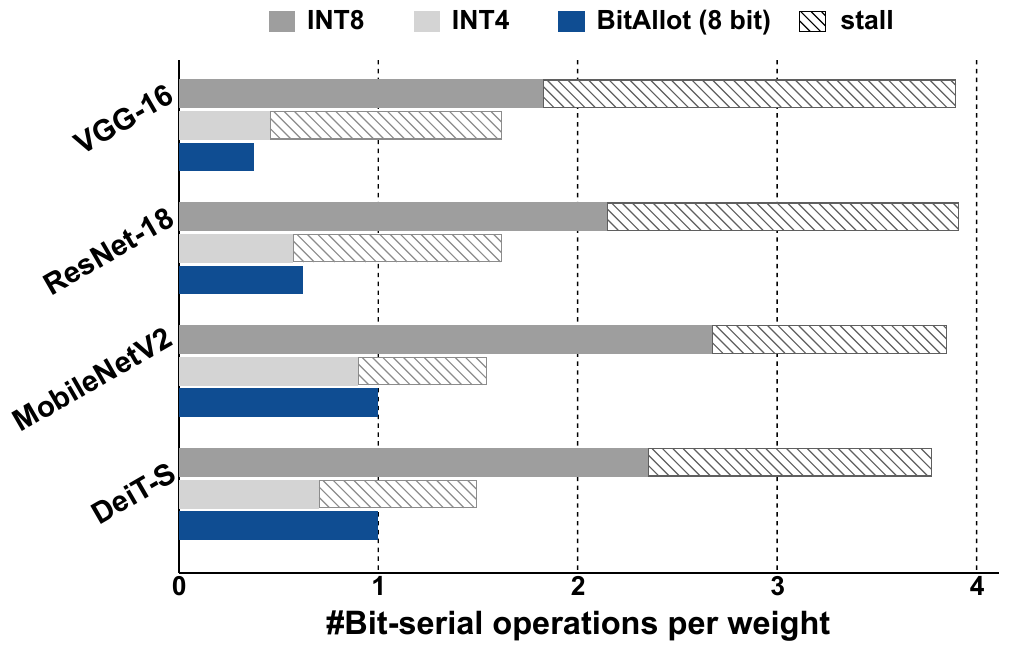}
\caption{Bit-serial operations per weight for INT8, INT4, and \method{} (this work). Solid bars show non-zero terms and hatched bars show stalls. \method{} removes stalls and requires fewer total operations than INT4.}
\label{fig:modelsparsity}
\end{figure}

Fig.~\ref{fig:modelsparsity} quantifies how much of the cycle reduction from zero-bit skipping carries over to a \ac{PE} array. On average, an INT8 weight has between 1.8 and 2.7 non-zero terms among its seven magnitude bits, allowing zero-bit skipping to remove more than 60\% of the bit-serial operations. However, the \acp{PE} of an array advance together, and a row whose weights have fewer terms stalls until the row with the most terms finishes. When every group of a layer runs for the same number of cycles, stalls introduce up to 2 extra operations per weight. Lowering precision to INT4 reduces this overhead but still incurs stalls and degrades accuracy.

Prior work speeds up execution and balances workloads by fixing term counts before deployment. BitCluster~\cite{li2022bitcluster} and Bit-Balance~\cite{sun2024bitbalance} constrain the number of terms for each weight individually, without accounting for how term demand varies across weights. Group budgets instead bound only the group term count and leave individual weights free to differ~\cite{kung2020termquant,chen2024bbs,huang2023stp}, offering greater flexibility in how terms are distributed across weights. However, among these approaches, post-training methods drop terms regardless of output error and degrade accuracy, whereas training-based methods recover accuracy at the cost of expensive backpropagation.

\begin{figure*}[!t]
\centering
\includegraphics[width=0.92\textwidth]{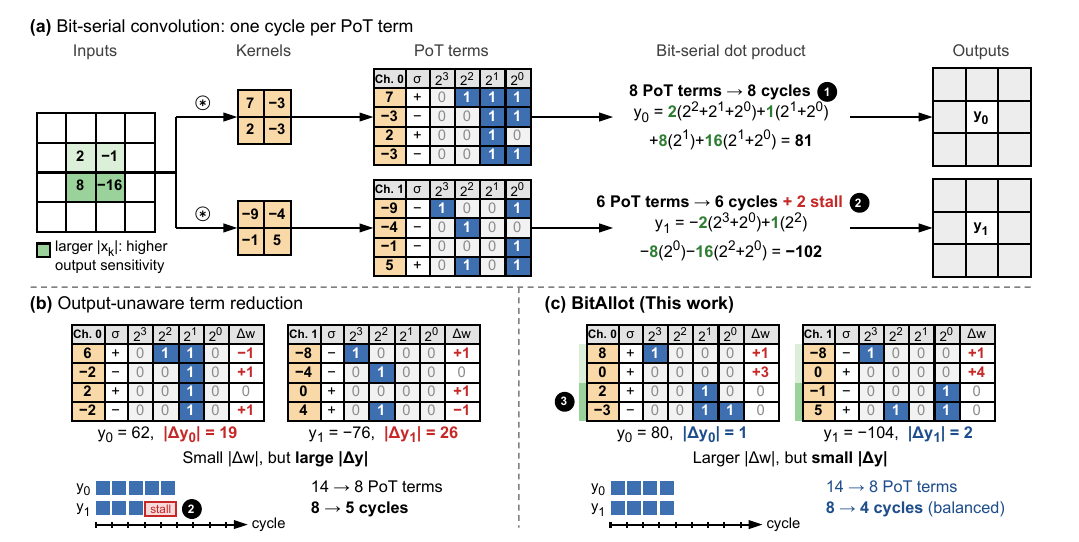}
\caption{Bit-serial convolution with a shared term budget. (a)~Each weight is a sum of \ac{PoT} terms, and a bit-serial \ac{PE} spends one cycle per term~\ding{182}. The channel with fewer terms stalls~\ding{183}. (b)~Output-unaware reduction keeps the eight largest terms of the two channels regardless of output errors and workload balance. (c)~\method{} gives each channel a budget of four terms and allots them by their effect on the output, which scales with the input magnitude~\ding{184}. The output error is small, and every channel takes the same number of cycles.}
\label{fig:concept}
\end{figure*}

In this work, we allot the term budget by the effect of each term on the output. As Fig.~\ref{fig:concept} shows, every group of weights along the dot product shares a budget of $B$ \ac{PoT} terms, so every \ac{PE} spends the same $B$ cycles per weight group and no row waits for another. Within each group's budget, \method{} allots every term to the weight where that term reduces the output error most. Because a weight error scales with its input magnitude and interacts across correlated inputs, sensitive weights receive more terms while insensitive ones take coarser representations, preserving accuracy without retraining. Paired with a dedicated bit-serial accelerator that executes fixed-budget groups across convolutional networks and vision transformers, \method{} eliminates synchronization stalls while keeping both accuracy loss and calibration overhead low.

The contributions of this work are as follows:
\begin{enumerate}[nosep]
\item We formulate group-budgeted term allotment as a constrained second-order optimization problem and address it with a post-training flow. Guided by the Hessian of the layer output error, the flow jointly allots terms within each weight group and compensates for residual errors in subsequent groups. Relying only on forward passes, full-network calibration finishes within minutes on a single GPU.
\item We co-design a bit-serial accelerator that executes the calibrated models and accepts the budget $B$ as a run-time parameter for each layer. An on-chip \ac{SIMD} engine handles nonlinear operations such as activation functions and normalization. We implement and evaluate the accelerator with post-layout simulation in a 12\,nm FinFET process.
\item Experiments and ablation studies on convolutional networks and vision transformers across ImageNet and CIFAR-10 show that \method{} speeds up zero-bit-skipping bit-serial execution by 2.4$\times$ to 3.2$\times$ with at most 1 percentage point (pp) of accuracy loss. In post-layout evaluation at 0.70\,V and 600\,MHz, the 0.45\,mm$^2$ accelerator achieves 14.1\,TOPS/W and 1352\,GOPS/mm$^2$.
\end{enumerate}
\section{Background and Related Work}
\label{sec:background}

\subsection{Bit-Serial Computation}
\label{sec:bg:bitserial}

Stripes~\cite{judd2016stripes} serializes the activations at a per-layer precision and gains speed only as this precision shrinks, while the zero bits within them still cost cycles. Pragmatic~\cite{albericio2017pragmatic} skips these zero bits by encoding each non-zero bit as the offset of a \ac{PoT} term. Later designs skip more of the zero bits at a cost in hardware or accuracy. Laconic~\cite{sharify2019laconic} serializes both operands, and its cycle count scales with the product of the two term counts. Bitlet~\cite{lu2021bitlet} lets any lane take a non-zero bit of any weight in a group, at the cost of multiplexers that take 35.9\% of its \ac{PE} area~\cite{chen2024bbs}, and BitWave~\cite{shi2024bitwave} flips bits to create all-zero bit columns to skip, which constrains the values a group can represent and costs accuracy~\cite{wang2024bsvit}. AdaS-Pro~\cite{ling2025adaspro} selects which operand to serialize, BitFair~\cite{li2026bitfair} adds learnable early termination and adaptive bit ordering, and BSDiT~\cite{wang2026bsdit} extends bit-serial computation to diffusion transformers. These designs skip the zero bits that the stored weights expose, but the number of non-zero bits still differs from weight to weight, and the \acp{PE} that work in parallel have to wait for the one with the most non-zero bits.
\subsection{Workload Imbalance}
\label{sec:bg:imbalance}

To reuse their operands, \acp{PE} that advance together apply different weights, for example, those of different output channels, to shared activations. The \ac{PE} whose weights hold the most terms sets the cycle count, and the others stall until it finishes. Run-time designs rebalance the work across the \acp{PE} in hardware. Laconic and Bit-Tactical~\cite{delmaslascorz2019bittactical} add per-lane queues and multiplexers on the activation path. In both designs the utilization remains data-dependent, leaving residual imbalance despite the extra run-time hardware.

Prior work also addresses the imbalance offline for weight-serial hardware at two granularities. The first is a term limit per weight. BitCluster~\cite{li2022bitcluster} constrains the weights of a model or layer to a fixed number of non-zero bits, Bit-Balance~\cite{sun2024bitbalance} lets this limit differ between output channels, and BSViT~\cite{wang2024bsvit} splits the magnitude bits of each weight into a low and a high bit field and limits the terms within each field. BRIM~\cite{manjunath2026brim} sets each weight's term limit inversely to its activation's non-zero bit count and handles residual imbalance with run-time rebalancing hardware. A per-weight limit balances the \acp{PE}, but it constrains how the terms are distributed across the weights that contribute to the same output. The second is a term budget per group, as used in TQ~\cite{kung2020termquant}, STP~\cite{huang2023stp}, and BBS~\cite{chen2024bbs}, which bounds only the total term count in a weight group while leaving individual weights free to differ.

\subsection{Term Reduction}
\label{sec:bg:reduction}
Most prior term-reduction methods select terms using a proxy for the output error. TQ~\cite{kung2020termquant} keeps the largest terms of a group, a rule that is easy to apply but blind to the inputs. BitCluster~\cite{li2022bitcluster} rounds each weight to the nearest value with its allowance of non-zero bits, and BBS~\cite{chen2024bbs} fills its pruned bit columns with the constant that minimizes weight error. These rules measure the error of each weight on its own. However, the output error combines the weight errors scaled by their inputs. The same error costs more on a larger input, and the errors on correlated inputs can add up or cancel. DWP~\cite{ahn2022dwp}, Bit-Pruner~\cite{zhao2023bitpruner}, and BitPattern~\cite{wang2025bitpattern} prune weight bits or bit patterns, and SBQ~\cite{ling2025sbq} keeps significant bits per operand without a group budget. Training-based methods recover the accuracy loss instead of avoiding it. STP~\cite{huang2023stp} retrains the network under a group budget, while APoT~\cite{li2020apot}, UPoT~\cite{xia2023upot}, and HSTLQ~\cite{jeong2026hstlq} train the weights as sums of a few \ac{PoT} terms. Retraining can achieve high accuracy, but it requires hours to days of GPU time.

Hessian-based post-training methods capture both effects without training. Estimated from a small calibration set, the Hessian of the layer output error measures how much each weight error costs at the output and how the errors of different weights interact. Optimal Brain Surgeon~\cite{hassibi1993obs} uses it to choose which weights to prune. AdaRound~\cite{nagel2020adaround} learns the rounding of each weight against the layer output, and OBQ~\cite{frantar2022obq} and GPTQ~\cite{frantar2023gptq} use the Hessian to round the weights to a uniform grid and compensate for the rounding error in the remaining weights. In contrast, \method{} uses the Hessian to jointly allot each group's shared term budget and compensate subsequent groups without retraining, requiring fewer terms than prior \ac{PTQ} methods within 1\,pp of accuracy loss and finishing in minutes.
\section{Algorithm}
\label{sec:ba-allotment}

Convolutional and linear layers often account for much of the computation in neural network inference. Each output is a weighted sum of inputs computed with \ac{MAC} operations. An unfolded convolution and a linear layer share the same dot-product form:
\begin{equation}
 y=\sum_{k=1}^{K}w_k\cdot x_k,
\label{eq:ba-conventional-conv}
\end{equation}
where $K$ is the reduction length. For a convolution, $K$ is the number of input channels times the kernel size, whereas for a linear layer, $K$ is the number of input features. Quantized networks commonly represent weights $w_k$ and activations $x_k$ as low-precision integers for deployment. Let $\beta$ denote the bit width of the signed weights.

Weight-serial computation replaces each weight multiplication with a sequence of shifted activation additions. Each weight is represented in sign-magnitude form as a sum of signed \ac{PoT} terms:
\begin{equation}
 w_k=\sigma_k\sum_{p=0}^{\beta-2}b_{k,p}2^p,
\label{eq:ba-weight-decomposition}
\end{equation}
where $\sigma_k\in\{-1,+1\}$ is the sign and $b_{k,p}\in\{0,1\}$ is the magnitude bit at position $p$ of $w_k$. The activation retains its two's-complement representation and is processed in parallel, while the weight terms are applied serially. Substituting \eqref{eq:ba-weight-decomposition} into \eqref{eq:ba-conventional-conv} gives
\begin{equation}
\begin{aligned}
 y&=\sum_{k=1}^{K}\sum_{p=0}^{\beta-2} \sigma_k b_{k,p}\,2^p x_k\\
  &=\sum_{k=1}^{K}\sum_{\substack{p=0\\b_{k,p}\ne0}}^{\beta-2} \sigma_k\bigl(x_k\ll p\bigr),
\end{aligned}
\label{eq:ba-bitserial-conv}
\end{equation}
where $\ll p$ denotes a left shift by $p$ positions. Because a zero-bit-skipping \ac{PE} executes one term per cycle, the cycle count of $w_k$ equals its \ac{PoT} term count $\tau(w_k)$. For example, $8=(1000)_2$ costs one cycle, whereas $7=(0111)_2$ costs three.

\subsection{Group-Shared Term Budget}
\label{sec:ba-group-budget}

\begin{figure}[!t]
\centering
\includegraphics[width=\columnwidth]{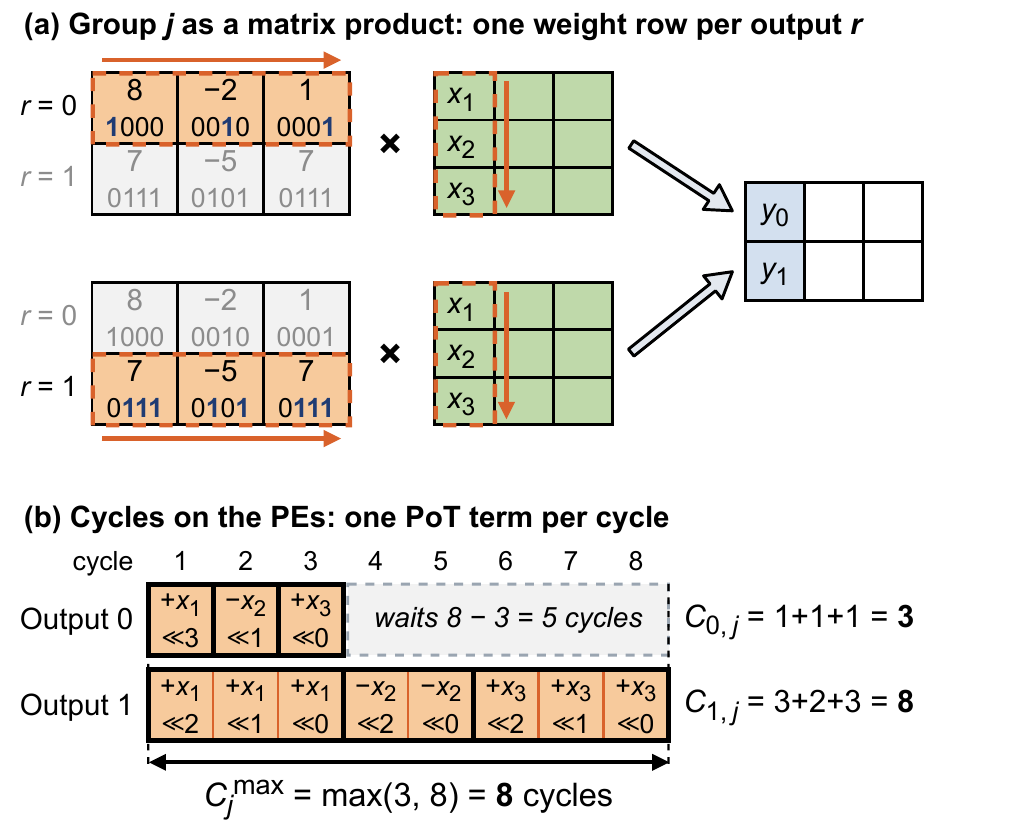}
\caption{Cycle count of group $j$ for two outputs that share an input column. Output~0 needs 3 cycles and output~1 needs 8, and output~0 waits 5 cycles.}
\label{fig:ba-group-cycles}
\end{figure}

Let $w_{r,k}$ denote weight $k$ for output $r$ among the outputs computed concurrently. Each output's weight row is partitioned into $N_G=\lceil K/G\rceil$ groups of $G$ consecutive weights. Let $\mathcal{G}_j$ contain the weight indices of group $j$. Since a \ac{PE} processes one \ac{PoT} term per cycle, output $r$ requires
\begin{equation}
 C_{r,j}=\sum_{k\in\mathcal{G}_j}\tau(w_{r,k})
\label{eq:ba-output-cycles}
\end{equation}
cycles to process this group. Since the \acp{PE} advance together, the common processing time is set by the output requiring the most cycles:
\begin{equation}
 C_j^{\max}=\max_{r}C_{r,j}.
\label{eq:ba-array-cycles}
\end{equation}
Output $r$ therefore waits for $C_j^{\max}-C_{r,j}$ cycles after processing its terms. Fig.~\ref{fig:ba-group-cycles} illustrates the calculation for two outputs $r\in\{0,1\}$ and $\mathcal{G}_j=\{1,2,3\}$.

We prescribe a term budget $B$ for each output's weight group:
\begin{equation}
 \sum_{k\in\mathcal{G}_j}\tau(w_{r,k})\le B \quad\text{for every }r,j.
\label{eq:ba-shared-budget}
\end{equation}
This constraint ensures $C_{r,j}\le B$ for every output, and hence $C_j^{\max}\le B$. The budget is shared among the weights within one output group. An individual weight may receive several terms while another receives none. This freedom lets the method preserve important output contributions within the cost constraint.

To bound the cycles $C_j^{\max}$ required to process a group, prior post-training methods such as TQ~\cite{kung2020termquant} rank the terms of a group by their \ac{PoT} magnitude and keep the largest ones, without regard to the inputs. This ignores the joint effect of the weights on the same output and can lead to large output errors. Let $\mathbf{w}^{\mathrm{ref}}$ denote the scaled floating-point weights of one output, and let $\mathbf{w}$ denote the integer weights to be determined. The output error $\Delta y$ of group $j$ caused by the weight changes is
\begin{equation}
 \Delta y=\sum_{k\in\mathcal{G}_j}(w_k-w_k^{\mathrm{ref}})x_k.
\label{eq:ba-input-weighted-error}
\end{equation}

Thus, a weight error $\Delta w_k=w_k-w_k^{\mathrm{ref}}$ is weighted by~$x_k$, allowing terms saved on insensitive weights to be allotted to more sensitive weights in the same group. We therefore formulate term allotment as a constrained optimization problem minimizing layer output error under the shared budget.

\subsection{Allotment Objective}
\label{sec:ba-allotment-objective}

Consider a single output, with $\mathbf{w}^{\mathrm{ref}}\in\mathbb{R}^{K}$ and $\mathbf{w}\in\mathcal{V}^{K}$, where $\mathcal{V}=\{q\in\mathbb{Z}:|q|\le2^{\beta-1}-1\}$. Let $\Delta\mathbf{w}=\mathbf{w}-\mathbf{w}^{\mathrm{ref}}$. Given $N$ input vectors $\mathbf{x}^{(1)},\ldots,\mathbf{x}^{(N)}$ of the layer from the calibration set, the mean squared output error is
\begin{equation}
\begin{split}
  \mathcal{L}(\mathbf{w}) &=\frac{1}{N}\sum_{n=1}^{N} \left[\Delta\mathbf{w}^{\mathsf{T}}\mathbf{x}^{(n)}\right]^2\\
    &=\Delta\mathbf{w}^{\mathsf{T}} \!\left(\frac{1}{N}\sum_{n=1}^{N}\mathbf{x}^{(n)}\bigl(\mathbf{x}^{(n)}\bigr)^{\!\mathsf{T}}\right)\! \Delta\mathbf{w}\\
    &=\Delta\mathbf{w}^{\mathsf{T}} \mathbf{H}\,\Delta\mathbf{w},
\end{split}
\label{eq:ba-output-loss}
\end{equation}
where the input second-moment matrix $\mathbf{H}$, with $2\mathbf{H}$ the Hessian of~$\mathcal{L}$, scales the cost of each weight error by its effect on the output. A large diagonal entry $H_{ii}$ indicates a typically large input magnitude $|x_i|$ that makes errors in $w_i$ costly, whereas a small $H_{ii}$ allows a coarser representation of $w_i$. Off-diagonal entries $H_{ik}$ capture correlations between inputs. A non-zero $H_{ik}$ couples the error costs of $w_i$ and $w_k$, requiring their term allotment to be considered jointly. Because the budget~\eqref{eq:ba-shared-budget} constrains each output separately, the problem is solved for each output independently.

The objective is to find integer weights that minimize $\mathcal{L}(\mathbf{w})$ while keeping the total term count $\sum_{k\in\mathcal{G}_j}\tau(w_k)$ within the budget $B$ for each of the $N_G$ groups:
\begin{equation}
\begin{aligned}
  \min_{\mathbf{w}\in\mathcal{V}^{K}}\quad &\mathcal{L}(\mathbf{w})=\Delta\mathbf{w}^{\mathsf{T}} \mathbf{H}\,\Delta\mathbf{w}\\
  \text{subject to}\quad &\sum_{k\in\mathcal{G}_j}\tau(w_k)\le B,\quad j=1,\ldots,N_G.
\end{aligned}
\label{eq:ba-layer-objective}
\end{equation}

\subsection{Allotment Procedure}
\label{sec:ba-allotment-procedure}

We solve \eqref{eq:ba-layer-objective} sequentially across groups. For each group, we determine the integer weights under the budget and propagate the quantization error to update the targets of subsequent groups. This decomposition maintains targets $\mathbf{u}$, initialized to $\mathbf{w}^{\mathrm{ref}}$ and updated after each group to absorb the error of fixed groups. For group~$j$, the weights of earlier groups are fixed, and the remaining weights, those of groups $j\!+\!1,\ldots,N_G$ indexed by~$\mathcal{R}$, are left free. Minimizing $\mathcal{L}$ over the free weights leaves a quadratic function of the error of group~$j$, whose matrix~$\mathbf{M}_j$ is the Schur complement of $\mathbf{H}_{\mathcal{R}\mathcal{R}}$ in the submatrix of~$\mathbf{H}$ for groups $j,\ldots,N_G$~\cite{frantar2022obq}. The problem for group~$j$ is
\begin{equation}
\begin{aligned}
  \min_{\mathbf{w}_j\in\mathcal{V}^{G}}\quad &E(\mathbf{w}_j)=(\mathbf{w}_j-\mathbf{u}_j)^{\mathsf{T}} \mathbf{M}_j\,(\mathbf{w}_j-\mathbf{u}_j)\\
  \text{subject to}\quad &\sum_{i\in\mathcal{G}_j}\tau(w_i)\le B.
\end{aligned}
\label{eq:ba-group-loss}
\end{equation}

Exhaustive search over the $(2^{\beta}-1)^{G}$ assignments of a group across every layer is intractable, motivating a greedy initialization followed by a local search. As summarized in Algorithm~\ref{alg:ba-allotment}, each group is solved in three steps. First, \emph{initialization} distributes terms across weights using per-weight error estimates from the diagonal of~$\mathbf{M}_j$. Second, \emph{refinement} adjusts both values and term counts under the full group metric~$\mathbf{M}_j$. Third, \emph{compensation} propagates the group's quantization error to the targets of all subsequent groups. For a given term count~$t$, let $\nu_t(z)=\arg\min_{q\in\mathcal{V},\,\tau(q)\le t}|z-q|$ round a real value~$z$ to the nearest integer with at most $t$ terms.

\begin{algorithm}[!t]
\caption{BitAllot term allotment}
\label{alg:ba-allotment}
\begin{algorithmic}[1]
\Require pretrained model, calibration set $\mathcal{D}$, budget $B$, group size $G$
\Ensure quantized model
\Function{AllotOutput}{$\mathbf{w}^{\mathrm{ref}},\mathbf{H},\{\mathbf{M}_j\},B,G$}
  \State $\mathbf{u}\gets\mathbf{w}^{\mathrm{ref}}$
  \For{$j=1,\ldots,N_G$}
    \State$c_i(t)\gets m_{ii}[\nu_t(u_i)-u_i]^2\;\forall\,i\in\mathcal{G}_j$
    \State $t_i\gets$ spend $\le\!B$ by largest $\rho_i(t_i,\Delta t)>0$
    \State $w_i\gets\nu_{t_i}(\hat{u}_i)$ for $i\in\mathcal{G}_j$ by index
    \State $\gamma_i\gets\sum_k m_{ik}(w_k\!-\!u_k)/m_{ii}\;\forall\,i\in\mathcal{G}_j$
    \Repeat
      \Repeat
        \State $(i,t)\gets\arg\min_{i,t}E$ within $B$
        \State \textbf{if} $E$ drops: $w_i\gets\nu_t(w_i\!-\!\gamma_i)$; update $\gamma$
      \Until{no update decreases $E$}
      \Repeat
        \State $\tilde{w}_a\gets\nu_{\tau(w_a)-1}(w_a\!-\!\gamma_a)\;\forall\,a\,{:}\,\tau(w_a)\!>\!0$
        \State $\tilde{w}_b^{a,s}\gets\nu_s(w_b\!-\!\gamma_b\!-\!m_{ba}(\tilde{w}_a\!-\!w_a)/m_{bb})$
        \State $(a,b,s)\gets\arg\min_{a\ne b,\,s}E$ within $B$
        \State \textbf{if} $E$ drops: $w_a\!\gets\!\tilde{w}_a$, $w_b\!\gets\!\tilde{w}_b^{a,s}$; update $\gamma$
      \Until{no update decreases $E$}
    \Until{no update or 2 rounds}
    \State $\mathcal{R}\gets$ indices of weights in groups after $j$
    \State $\mathbf{u}_{\mathcal{R}} \gets \mathbf{u}_{\mathcal{R}} - \mathbf{H}_{\mathcal{R}\mathcal{R}}^{-1}\mathbf{H}_{\mathcal{R},\mathcal{G}_j}(\mathbf{w}_j - \mathbf{u}_j)$
  \EndFor
  \State \Return $\mathbf{w}$
\EndFunction
\Statex
\For{each layer}
  \State $\{\mathbf{x}^{(n)}\}_{n=1}^{N}\gets$ layer inputs on $\mathcal{D}$
  \State $\mathbf{H}\gets\frac{1}{N}\sum_{n}\mathbf{x}^{(n)}\bigl(\mathbf{x}^{(n)}\bigr)^{\!\mathsf{T}}$; precompute $\{\mathbf{M}_j\}$
  \State $\mathbf{w}\!\gets\!\Call{AllotOutput}{\mathbf{w}^{\mathrm{ref}},\!\mathbf{H},\!\{\mathbf{M}_j\},\!B,\!G}$ per output
\EndFor
\end{algorithmic}
\end{algorithm}

\subsubsection{Initialization}

The initialization distributes terms using a separable approximation. Dropping the off-diagonal entries $m_{ik}$ of~$\mathbf{M}_j$ reduces the group objective to $E\approx\sum_i m_{ii}(w_i-u_i)^2$. Under this approximation each weight is independent. Given $t$ terms, the best value for weight~$i$ is the nearest admissible integer $w_i=\nu_t(u_i)$, with an approximate cost
\begin{equation}
  c_i(t)=m_{ii}\bigl[\nu_t(u_i)-u_i\bigr]^2.
  \label{eq:ba-diag-cost}
\end{equation}
Starting with $t_i=0$ terms for every weight~$i$, the procedure compares feasible additions of $\Delta t$ terms using the per-term error reduction
\begin{equation}
  \rho_i(t,\Delta t)=\frac{c_i(t)-c_i(t+\Delta t)}{\Delta t}.
  \label{eq:ba-marginal-gain}
\end{equation}
The addition with the largest positive $\rho_i(t_i,\Delta t)$ increases $t_i$ by $\Delta t$, and the process repeats until no beneficial addition remains. Here additions of $\Delta t>1$ terms are considered because some integer values require multiple terms to represent. A single additional term may yield no reduction in $c_i$, while two or more together do. After this step, the weights are rounded in index order to $w_i=\nu_{t_i}(\hat{u}_i)$, where $\hat{u}_i$ minimizes~$E$ with the earlier weights fixed and the later weights free.

\subsubsection{Refinement}

Because the initialization allots the term counts from the diagonal of~$\mathbf{M}_j$ alone, the counts ignore the off-diagonal entries that capture correlations. A weight error that appears costly in isolation may be partially canceled by a correlated weight, and the count allotment cannot exploit this. Refinement improves the solution by using the full metric~$\mathbf{M}_j$ to generate candidate updates, which fall into two categories.

\begin{enumerate}[label=(\alph*)]
\item \emph{Individual update.} With all other weights fixed, the unconstrained real-valued minimizer~$w_i^{*}$ of~$E$ and the correction~$\gamma_i$ satisfy
\begin{equation}
\begin{aligned}
  \gamma_i&=\frac{\sum_{k\in\mathcal{G}_j}m_{ik}(w_k-u_k)}{m_{ii}},\\
  w_i^{*}&=w_i-\gamma_i,
\end{aligned}
  \label{eq:ba-1d-min}
\end{equation}
where $m_{ik}$ are entries of~$\mathbf{M}_j$. The correction $\gamma_i$ is obtained by setting $\partial E/\partial w_i = 0$ and absorbs the errors of all group members, weighted by their correlation with weight~$i$. The conditional optimum $w_i^{*}$ is then rounded to the nearest admissible integer $\nu_t(w_i^{*})$.

\item \emph{Pairwise update.} Once the budget is fully spent, no individual update can increase any weight's term count without exceeding~$B$. A pairwise candidate overcomes this by transferring terms between two weights. Weight~$a$ first releases at least one term by rounding to the nearest value with at most $\tau(w_a)-1$ terms, $\tilde{w}_a=\nu_{\tau(w_a)-1}(w_a^{*})$. Replacing~$w_a$ with~$\tilde{w}_a$ shifts the conditional minimizer of every correlated weight, and the updated correction and candidate for weight~$b$ become
\begin{equation}
\begin{aligned}
  \gamma'_b&=\gamma_b+\frac{m_{ba}}{m_{bb}}(\tilde{w}_a-w_a),\\
  \tilde{w}_b^{a,s}&=\nu_s(w_b-\gamma'_b),
\end{aligned}
  \label{eq:ba-transfer-update}
\end{equation}
where $s$ is the number of terms allowed for weight~$b$, varied to keep the group total within~$B$. All ordered pairs $a\ne b$ with $\tau(w_a)>0$ and values of~$s$ are evaluated. A pair is accepted when the combined change reduces~$E$, even if releasing~$a$'s term alone would increase it.
\end{enumerate}

Refinement alternates individual and pairwise updates for at most two rounds, since a pairwise update can enable individual improvements that were previously unavailable. In each round, the best individual candidate is applied until none decreases~$E$, followed by the best pairwise candidate until none decreases~$E$. After each accepted candidate, the corrections~$\gamma_i$ are recomputed, since changing one weight shifts the conditional minimizers of the others.

\subsubsection{Compensation}

Once group~$j$ is refined, its $G$ weights are fixed together. Their quantization error contributes to the layer output error through the inputs of the fixed group. A later weight~$k$ can partially cancel this error when its input~$x_k$ correlates with the inputs of the fixed group, as captured by the off-diagonal entries of~$\mathbf{H}$. We exploit this by shifting the targets of all remaining weights to minimize~$\mathcal{L}$ given the errors of the fixed groups. Setting $\partial\mathcal{L}/\partial w_k=0$ for all remaining weights~$k$ gives the shift $\Delta\mathbf{u}_{\mathcal{R}}$ of their targets
\begin{equation}
  \mathbf{H}_{\mathcal{R}\mathcal{R}}\,\Delta\mathbf{u}_{\mathcal{R}}=-\mathbf{H}_{\mathcal{R},\mathcal{G}_j}(\mathbf{w}_j-\mathbf{u}_j).
  \label{eq:ba-compensation}
\end{equation}
The right-hand side propagates group~$j$'s error through the cross-correlations~$\mathbf{H}_{\mathcal{R},\mathcal{G}_j}$, and $\mathbf{H}_{\mathcal{R}\mathcal{R}}$ on the left-hand side distributes the correction among the remaining weights. Because shifting the targets changes which integer values best approximate them, the next group is allotted from these updated targets using the same initialization and refinement. Although this greedy sequential technique does not guarantee a global optimum, it yields accurate solutions without backpropagation and is widely used in neural network quantization~\cite{hassibi1993obs,lybrand2021gpfq,frantar2022obq,frantar2023gptq,chee2023quip}.

At the model level, layers are quantized sequentially. After each layer is fixed, its weights are replaced by the quantized values, and the calibration inputs for the next layer pass through all previously quantized layers. The matrix~$\mathbf{H}$ of each layer is therefore computed from the inputs it actually receives rather than the original floating-point inputs.
\section{Hardware Architecture}
\label{sec:hardware}

\subsection{Architecture Overview}
\label{sec:hw:overview}

\begin{figure}[!t]
\centering
\includegraphics[width=\columnwidth]{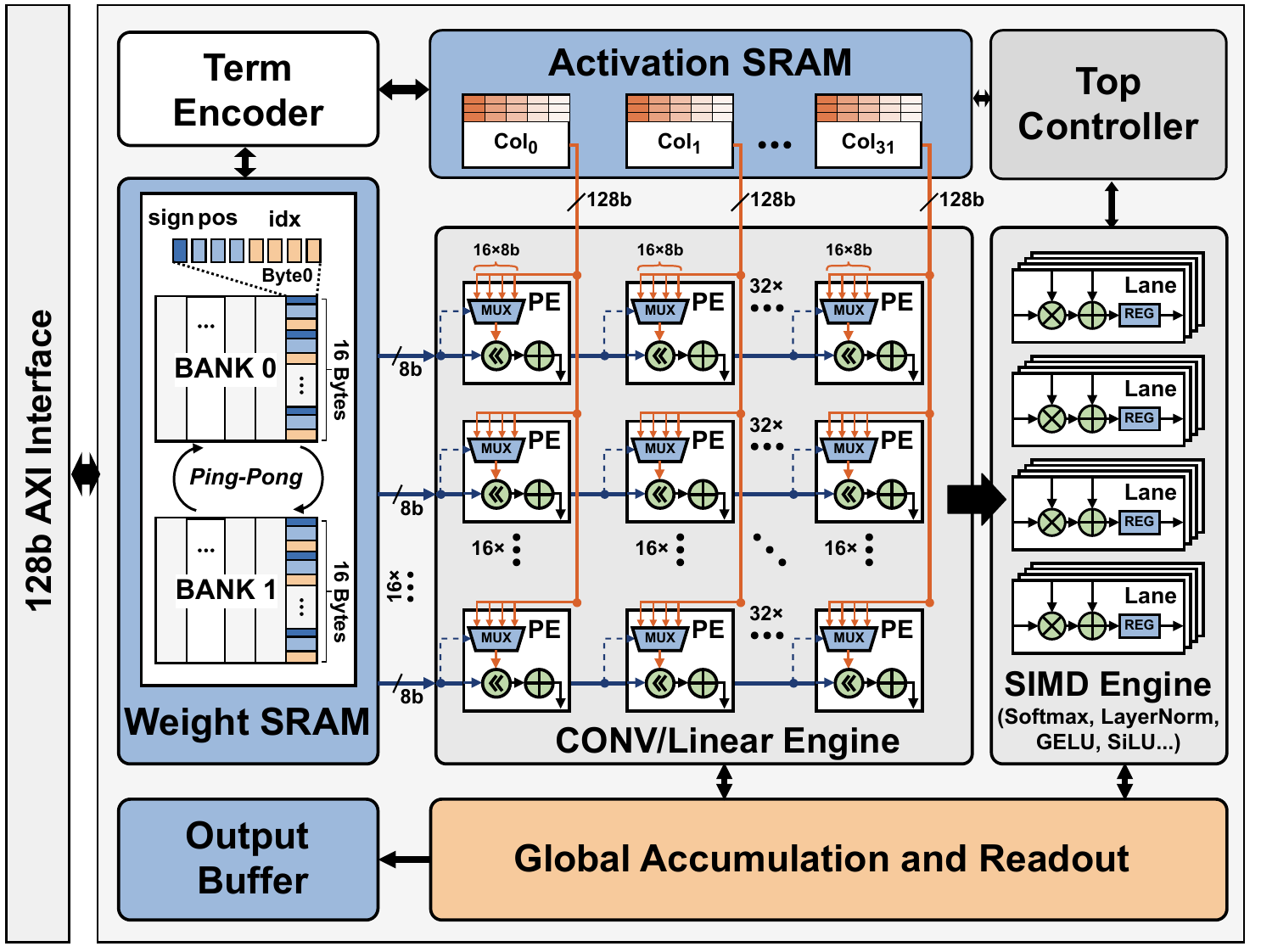}
\caption{\method{} accelerator architecture overview.}
\label{fig:arch}
\end{figure}

We design a dedicated bit-serial accelerator for \method{}. Fig.~\ref{fig:arch} illustrates its architecture, which integrates a bit-serial \ac{PE} array for convolutional and linear layers, a run-time term encoder for dynamic attention operands, and a \ac{SIMD} engine for normalization, nonlinear activations, and auxiliary element-wise operations. The on-chip memory hierarchy comprises a ping-pong weight SRAM, an activation SRAM, and an output buffer, all coordinated by a top-level controller that dispatches tasks and arbitrates data transfers. External data transfer occurs over a 128-bit AXI interface.

Data flows along two paths. For convolutional and linear layers, weight terms allotted offline are loaded as compact term streams into the weight SRAM, INT8 activations fill the activation SRAM, and the \ac{PE} array executes in an output-stationary manner. For self-attention, whose matrix-product operands exist only at run time, the term encoder converts one operand of each product into a term stream for the \ac{PE} array, while the \ac{SIMD} engine computes the softmax between the two products.

\subsection{Term Format and Bit-Serial PE}
\label{sec:hw:pe}

In our bit-serial implementation, weights are encoded into compact 1-byte terms, each packing a 1-bit sign, a 3-bit shift position, and a 4-bit intra-group weight index. Because input activations remain in standard INT8 two's-complement format, the \ac{PE} can directly select and shift the indexed activation using each incoming term byte. Consequently, partial sums are accumulated in two's complement without dedicated hardware overhead.

\begin{figure}[!t]
\centering
\includegraphics[width=\columnwidth]{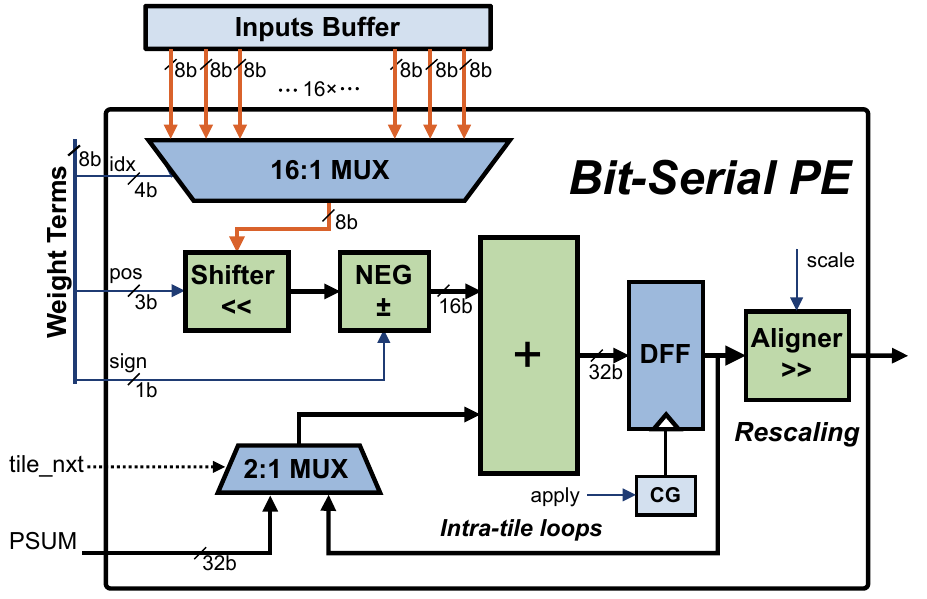}
\caption{Bit-serial \ac{PE} microarchitecture.}
\label{fig:pe}
\end{figure}

Fig.~\ref{fig:pe} details the microarchitecture of an individual bit-serial \ac{PE}. On each cycle, the 4-bit weight index of the broadcast term byte drives a 16-to-1 multiplexer to select the corresponding INT8 activation. The selected activation is sign-extended, left-shifted by the 3-bit term position, conditionally negated according to the 1-bit term sign, and accumulated by the adder. A 2-to-1 multiplexer ahead of the adder closes the intra-tile accumulation loop during group progression and switches at tile boundaries to load an incoming partial sum. An aligner then shifts the accumulated result, rescaling it to the fixed-point position of the partial sum. The final output across all tiles is routed either to the output buffer or to the \ac{SIMD} engine for further processing, depending on the layer type. To suppress unnecessary switching, the \ac{PE} incorporates accumulator clock gating. When a group has no remaining active term or the selected activation byte is zero, the accumulator register is clock-gated, preventing unnecessary updates in the datapath. This mechanism reduces dynamic power consumption without affecting the cycle count or output bits.

\subsection{Array Dataflow and Memory Organization}
\label{sec:hw:dataflow}

\begin{figure}[!t]
\centering
\includegraphics[width=\columnwidth]{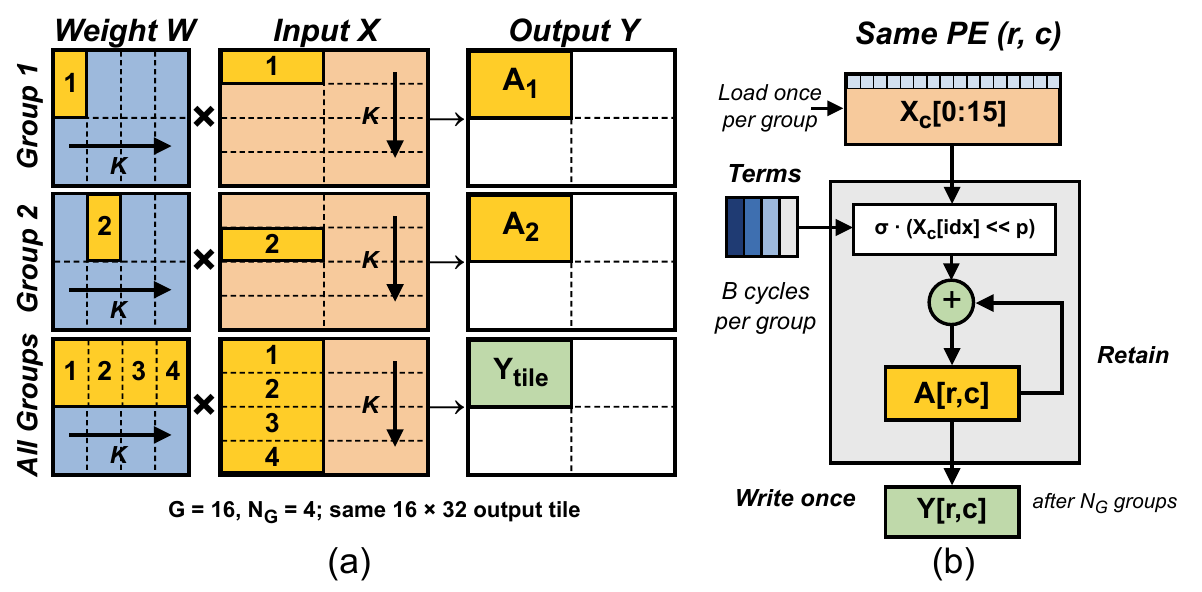}
\caption{Output-stationary execution in \method{}. (a)~Weight groups advance along $K$ and activation groups advance vertically while the $16\times32$ output tile stays in the array. (b)~Each \ac{PE} applies one term per cycle and drains its output after the last group.}
\label{fig:os_dataflow}
\end{figure}

Fig.~\ref{fig:os_dataflow} depicts the output-stationary array mapping, in which the 16 array rows correspond to output channels and the 32 columns correspond to spatial output positions, forming a 512-output tile. For a reduction length $K$ partitioned into $N_G=\lceil K/G\rceil$ groups, each \ac{PE} accumulates its partial sum in place as successive weight and activation groups step along $K$, draining the final result only after all $N_G$ groups complete. On every compute cycle, the weight bank delivers one 128-bit word of 16 term bytes, one per row. Along the row dimension, each term byte is broadcast to the 32 \acp{PE} of its row, which share this weight term while computing 32 different output positions. Along the column dimension, each column register holds one 16-element activation group while the array applies the $B$ terms of the matching weight group, one per cycle. The 16 \acp{PE} of a column share this activation group while computing 16 different output channels, and each \ac{PE} selects its own element with the index field of its term. Because all 512 \acp{PE} step to the next group on the same cycle, a tile spends $N_G B$ compute cycles.

Two on-chip SRAMs supply these streams. To hide the weight loading time, the weight SRAM consists of two ping-pong banks. While the array computes the current output-channel tile from one bank, the fetch engine writes the weights of the next output-channel tile into the other bank, one 128-bit word per cycle. Loading a tile takes $N_G B$ cycles, which fits within the $N_G B$ compute cycles spent on each resident output-position tile. Only the first tile of a layer exposes its loading time, after which the array does not stall waiting for weights. Each array column reads its activation group from the activation SRAM once every $B$ cycles into its column register. Each 16-byte term word is registered at the array boundary prior to row broadcast, decoupling the SRAM access path from the \ac{PE}'s combinational decode-and-accumulate critical path. On the output side, the output buffer receives the completed results of all \acp{PE} and holds one tile while the array computes the next, so that draining a tile overlaps with computing the following one.

\subsection{Run-Time Term Encoder}
\label{sec:hw:encoder}

\begin{figure}[!t]
\centering
\includegraphics[width=\columnwidth]{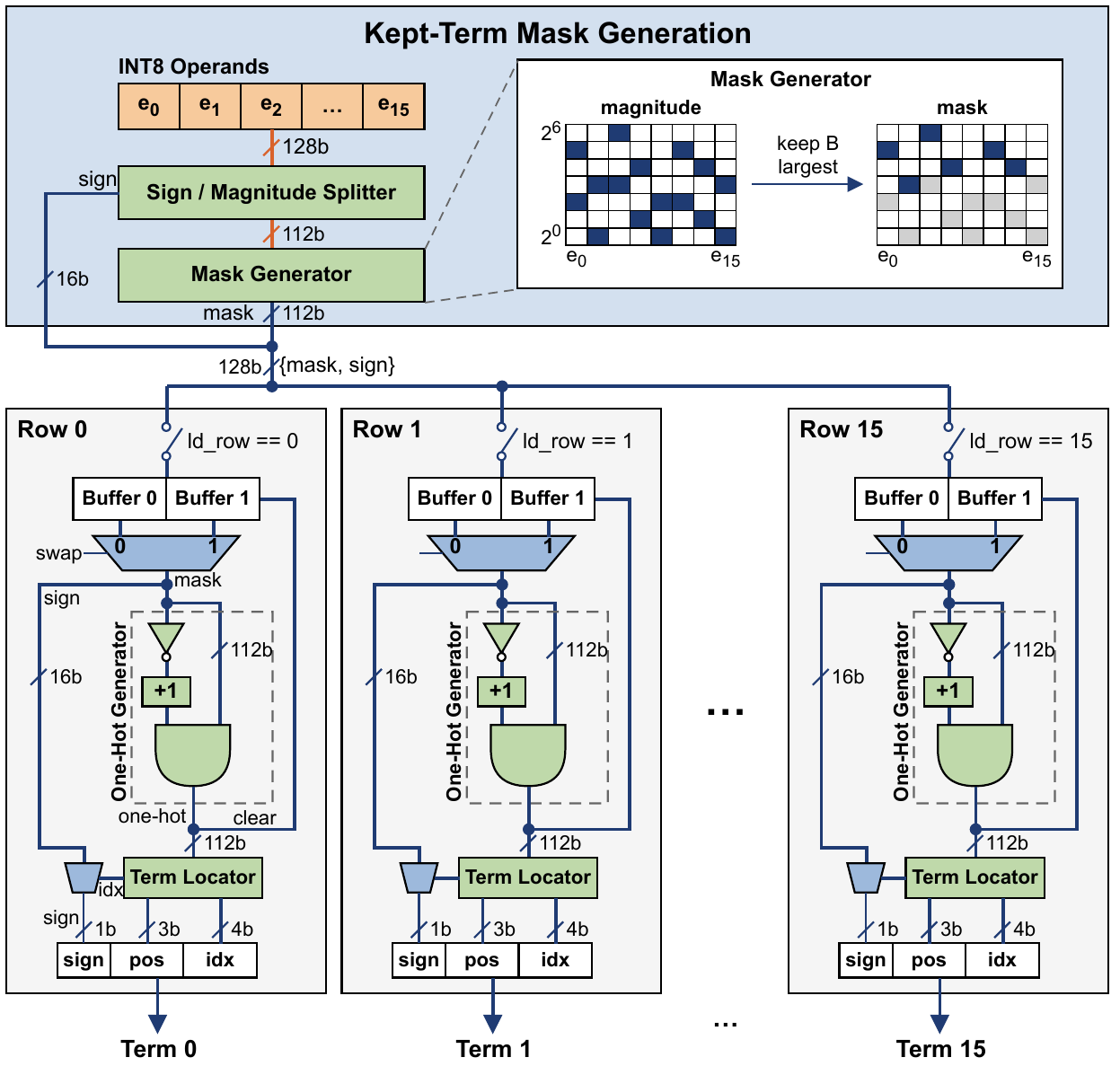}
\caption{Run-time term encoder. A mask generator marks the $B$ largest terms of each group, and each row encoder emits one term per cycle.}
\label{fig:enc}
\end{figure}

In transformer layer acceleration, data-dependent operands must be dynamically encoded into term streams at run time. With normalization and residual connections omitted, the output $\mathbf{Z}$ of a single-head transformer block given input tokens $\mathbf{X}$ is computed as
\begin{equation}
\begin{aligned}
 \mathbf{Q}&=\mathbf{X}\mathbf{W}_{Q},\quad \mathbf{K}=\mathbf{X}\mathbf{W}_{K},\quad \mathbf{V}=\mathbf{X}\mathbf{W}_{V},\\
 \mathbf{P}&=\operatorname{softmax}\Bigl(\underbrace{\mathbf{Q}\vphantom{\mathbf{Q}\mathbf{K}^{\mathsf T}}}_{\text{act}}\,\underbrace{\mathbf{K}^{\mathsf T}\vphantom{\mathbf{Q}\mathbf{K}^{\mathsf T}}}_{\text{enc}}\big/\sqrt{d_{\mathrm{h}}}\Bigr),\\
 \mathbf{Z}&=\phi\bigl(\underbrace{\mathbf{P}\vphantom{\mathbf{Q}\mathbf{K}^{\mathsf T}}}_{\text{enc}}\,\underbrace{\mathbf{V}\vphantom{\mathbf{Q}\mathbf{K}^{\mathsf T}}}_{\text{act}}\mathbf{W}_{O}\mathbf{W}_{1}\bigr)\mathbf{W}_{2},
\end{aligned}
\label{eq:hw-vit-block}
\end{equation}
where $d_{\mathrm{h}}$ is the head dimension, $\mathbf{W}_{O}$ is the output projection, and the multilayer perceptron has weights $\mathbf{W}_{1}$ and $\mathbf{W}_{2}$ and activation function~$\phi$. The weight operands $\mathbf{W}_{Q}$, $\mathbf{W}_{K}$, $\mathbf{W}_{V}$, $\mathbf{W}_{O}$, $\mathbf{W}_{1}$, and $\mathbf{W}_{2}$ are allotted offline by Algorithm~\ref{alg:ba-allotment} into precomputed term streams. By contrast, $\mathbf{Q}$, $\mathbf{K}$, $\mathbf{P}$, and $\mathbf{V}$ depend on the input and exist only at run time. Because the array takes one operand as a term stream and the other as INT8 activations, one operand of each pair must be encoded at run time. As annotated in \eqref{eq:hw-vit-block}, we encode $\mathbf{K}$ and $\mathbf{P}$ as term streams and keep $\mathbf{Q}$ and $\mathbf{V}$ as INT8 activations. To achieve this, our accelerator integrates a run-time term encoder that converts a group of INT8 elements into a group-budgeted term stream. Because these dynamic attention products form only a minor share of a vision transformer block compared with the static linear projections, a lightweight magnitude-based encoder avoids online Hessian computation and keeps the entire block on the same \ac{PE} array.

Fig.~\ref{fig:enc} shows the run-time term encoder. The upper half converts each group of an INT8 operand row into a mask that marks the terms to keep. In each cycle, one 128-bit word holding 16 INT8 elements $e_0,\ldots,e_{15}$ of an operand row enters the sign-magnitude splitter and yields 16 sign bits and a 112-bit magnitude field across the seven bit planes. To enforce the budget $B$, the mask generator scans the magnitude field from the highest plane down, and within each plane from element 0 to element 15, keeps the first $B$ set bits, and clears the others. The kept bits are stored in element-major order, from highest to lowest bit plane within each element, and each bit's location in the mask thus encodes the index and position of its term. The mask and the sign bits are broadcast to all 16 rows for subsequent term-byte generation.

The lower half holds 16 row encoders, one per array row. In each cycle, the one-hot generator isolates the lowest set bit of the stored mask. The single active bit marks the term to emit, and its location gives both the element index and the shift position. The term locator of the row reduces the 112-bit one-hot mask to a 4-bit index and a 3-bit position, and the index selects the sign of that element from the 16 stored sign bits. Sign, position, and index form the term byte of the row, and the selected bit is cleared from the mask so that the next cycle yields the next term. The 16 rows together emit one 128-bit term word per cycle. To overlap loading with term generation, each row encoder holds ping-pong buffers, where one buffer receives the mask of the next group while the other issues the terms of the current group. The 16 rows of a group arrive one 128-bit word per cycle, and row~$r$ writes the broadcast mask and sign bits into its fill buffer only when the fill counter $\texttt{ld\_row}=r$. The two buffers swap when the fill buffer is complete and the issue buffer has issued its $B$ terms. Filling 16 rows takes 16 cycles, so fresh encoded groups issue every $\max(16,B)$ cycles unless reused across output tiles. The emitted 128-bit stream has the format of an offline weight stream compatible with the \ac{PE} array.
\subsection{SIMD Engine}
\label{sec:hw:simd}

Between their matrix products, \ac{DNN} layers apply element-wise operations, nonlinear activations, and normalizations. To execute these operations on chip without transferring intermediate tensors to the host, we integrate a dedicated \ac{SIMD} engine. It comprises 16 integer lanes, a vector scratchpad, a 16-to-1 reduction tree, and a shared piecewise-linear coefficient bank, supplemented by scalar integer square-root and reciprocal units for normalization factors. It consumes INT32 inputs and emits INT8 outputs. The scratchpad holds inputs and intermediate vectors, and operations that need several steps thus cause no off-chip transfers.

The supported operations fall into three categories. First, simple element-wise operations such as residual addition, ReLU, and channel scaling execute across the 16 lanes in one pass, and average pooling additionally sums each row in the reduction tree. Second, sigmoid and the gating functions of GELU and SiLU are approximated by piecewise-linear curves. The curve of each function is prepared offline and loaded in advance, and the compute lanes evaluate the linear segment for every input. GELU and SiLU then multiply this value by the input kept in the scratchpad. Third, softmax, LayerNorm (LN), and per-token quantization depend on statistics of the whole row, which the reduction tree computes from the scratchpad. Softmax needs the row maximum and the exponential sum. LN needs the mean and the variance. Per-token quantization needs the largest magnitude. The scalar units turn these statistics into one scaling factor, and the 16 lanes apply it to every element of the row.
\section{Experimental Results}
\label{sec:evaluation}

\subsection{Experimental Setup}
\label{sec:eval:method}

\begin{figure}[!t]
\centering
\includegraphics[width=\columnwidth]{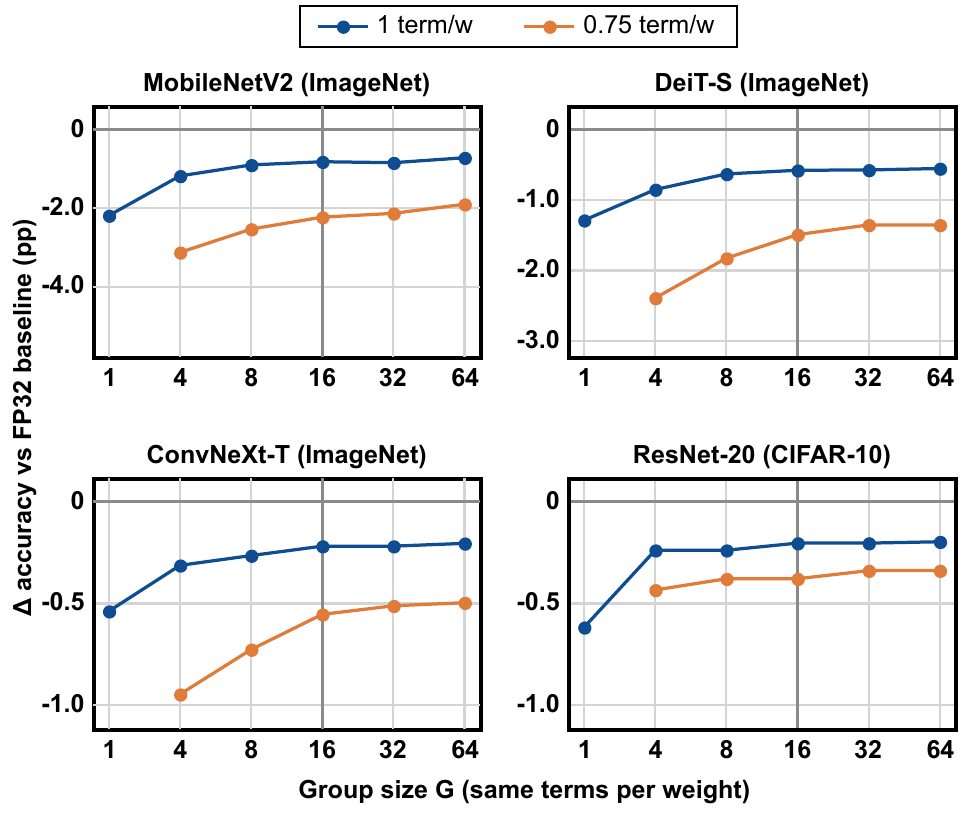}
\caption{Accuracy change relative to FP32 versus group size $G$ at 0.75 or 1 term per weight. Accuracy rises with $G$, but the gain shrinks beyond $G=16$.}
\label{fig:ablation}
\end{figure}

\subsubsection{Models and Datasets}
We evaluate \method{} across \ac{DNN} families on CIFAR-10~\cite{krizhevsky2009cifar} and ImageNet-1k~\cite{deng2009imagenet}: ResNet~\cite{he2016resnet}, DenseNet~\cite{huang2017densenet}, VGG~\cite{simonyan2015vgg}, MobileNet~\cite{sandler2018mobilenetv2}, ConvNeXt~\cite{liu2022convnext}, DeiT~\cite{touvron2021deit}, and ViT~\cite{dosovitskiy2021vit}. ImageNet models start from pretrained FP32 PyTorch/TIMM releases~\cite{paszke2019pytorch,wightman2019timm}, whereas CIFAR-10 FP32 models are trained from scratch at $32\times32$ input resolution. Network architectures remain unchanged and only \ac{PTQ} is applied.

\subsubsection{Calibration Settings}
\method{} is applied post-training, i.e., no model is retrained or fine-tuned. Activations are first quantized to INT8 with standard PyTorch quantization. A calibration dataset of 1024 samples, randomly drawn from the training set, is used to allot INT8 weight terms from the pretrained weights. In the vision transformers, the attention operands $\mathbf{K}$ and $\mathbf{P}$ are encoded at run time by the term encoder of Sec.~\ref{sec:hw:encoder}. These dynamic attention products account for only 4.1\% (ViT-B/16) and 7.8\% (DeiT-S) of total \acp{MAC}, while over 92\% use offline-allotted weights. Accuracy is evaluated on the ImageNet validation set and the CIFAR-10 test set.

\begin{figure*}[!t]
\centering
\includegraphics[width=\textwidth]{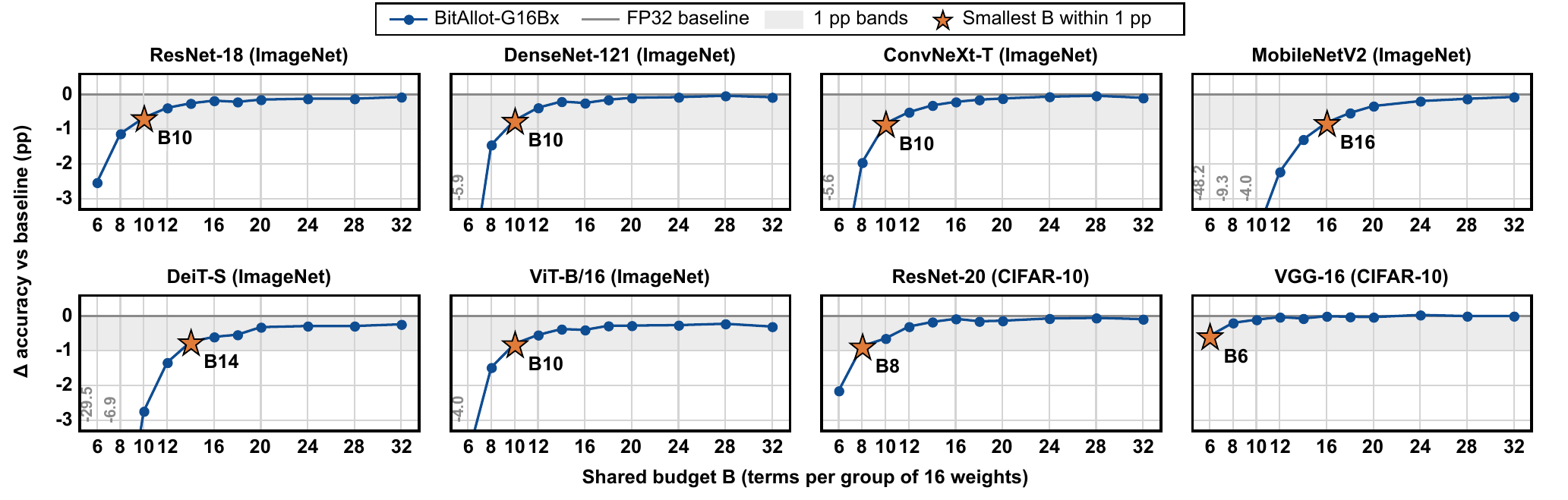}
\caption{Accuracy change of \method{} relative to FP32 versus term budget $B$, from 6 to 32 terms per group of $G=16$ weights (denoted \method{}-G16B$x$). Stars mark the smallest plotted $B$ with at most 1\,pp loss relative to FP32. Larger networks stay within 1\,pp at smaller budgets than compact networks such as MobileNetV2 and DeiT-S.}
\label{fig:accuracy}
\end{figure*}

\subsubsection{Hardware Implementation}
We implement the \method{} hardware accelerator at the register-transfer level using SystemVerilog. The design is synthesized with Cadence Genus in GlobalFoundries 12LP+ FinFET technology, then placed and routed with Cadence Innovus to obtain post-layout results. The post-layout netlist is simulated to verify functional correctness and capture \ac{SAIF} files. Together with post-layout parasitics extracted by Cadence Quantus, the \ac{SAIF}-annotated netlist is used for power estimation in Synopsys PrimePower.

\subsection{Algorithm Evaluation}
\label{sec:eval:accuracy}

\subsubsection{Group Size Ablation}
The group size $G$ balances allotment flexibility against calibration cost and hardware complexity. As Fig.~\ref{fig:ablation} shows, for most networks, the accuracy gain shrinks beyond $G=16$, and larger groups yield little additional benefit relative to their hardware overhead. For the small depthwise filters of MobileNetV2, the group size is capped at the 9 weights of a $3\times3$ filter and the budget is scaled to $\mathrm{round}(9B/G)$ terms, which keeps the terms per weight approximately unchanged. Dense convolutional and linear layers are not subject to this cap. Since a group size of 1 is equivalent to per-weight allotment, this ablation also shows that a group-shared budget yields higher accuracy than a per-weight budget.

\begin{table*}[!t]
\centering
\caption{Ablation of the steps of \method{}-G16 on ImageNet. A check mark indicates an enabled step.}
\label{tab:ablation_wide}
\footnotesize
\setlength{\tabcolsep}{3pt}
\providecommand{\ablwide}[2]{#1\rlap{\scriptsize #2}\hphantom{\scriptsize$\pm$0.00}}
\begin{tabular*}{\textwidth}{@{\extracolsep{\fill}}lccccccccc@{}}
\toprule
& Initial- & Refine- & Compen- & \multicolumn{2}{c}{ResNet-18 (69.76)$^{a}$} & \multicolumn{2}{c}{MobileNetV2 (72.14)$^{a}$} & \multicolumn{2}{c}{DeiT-S (79.86)$^{a}$} \\
\cmidrule(lr){5-6}\cmidrule(lr){7-8}\cmidrule(lr){9-10}
Configuration & ization & ment & sation & $B=12$ & $B=16$ & $B=12$ & $B=16$ & $B=12$ & $B=16$ \\
\midrule
Magnitude selection$^{b}$ &  &  &  & \ablwide{68.05}{$\pm$0.07} & \ablwide{69.08}{$\pm$0.05} & \ablwide{63.65}{$\pm$0.11} & \ablwide{68.75}{$\pm$0.08} & \ablwide{75.50}{$\pm$0.10} & \ablwide{78.09}{$\pm$0.07} \\
\midrule
Initialization & \ding{51} &  &  & \ablwide{69.06}{$\pm$0.08} & \ablwide{69.50}{$\pm$0.03} & \ablwide{67.71}{$\pm$0.06} & \ablwide{70.46}{$\pm$0.04} & \ablwide{77.41}{$\pm$0.15} & \ablwide{78.80}{$\pm$0.07} \\
Init. + refinement & \ding{51} & \ding{51} &  & \ablwide{69.24}{$\pm$0.01} & \ablwide{69.51}{$\pm$0.05} & \ablwide{68.56}{$\pm$0.03} & \ablwide{70.76}{$\pm$0.06} & \ablwide{77.50}{$\pm$0.07} & \ablwide{78.81}{$\pm$0.08} \\
Init. + compensation & \ding{51} &  & \ding{51} & \ablwide{69.28}{$\pm$0.02} & \ablwide{69.52}{$\pm$0.09} & \ablwide{69.19}{$\pm$0.11} & \ablwide{70.90}{$\pm$0.09} & \ablwide{77.97}{$\pm$0.02} & \ablwide{78.96}{$\pm$0.08} \\
\textbf{Full \method{}} & \ding{51} & \ding{51} & \ding{51} & \ablwide{\textbf{69.37}}{$\pm$0.04} & \ablwide{\textbf{69.58}}{$\pm$0.07} & \ablwide{\textbf{69.92}}{$\pm$0.07} & \ablwide{\textbf{71.33}}{$\pm$0.05} & \ablwide{\textbf{78.51}}{$\pm$0.08} & \ablwide{\textbf{79.25}}{$\pm$0.06} \\
\bottomrule
\end{tabular*}
\par\smallskip
\noindent\begin{minipage}{\textwidth}
\scriptsize\raggedright
$^{a}$ Top-1 accuracy in \%: mean $\pm$ standard deviation over three calibration seeds; parentheses in column headers give FP32 baselines.\par
$^{b}$ Magnitude selection keeps the $B$ largest-magnitude terms per 16-weight group.\par
\end{minipage}
\end{table*}

\begin{table}[!t]
\centering
\caption{ImageNet accuracy and quantization time of term-based methods.}
\label{tab:compare_cost}
\footnotesize
\setlength{\tabcolsep}{0.5pt}
\begin{tabular*}{\columnwidth}{@{\extracolsep{\fill}}lcccccc@{}}
\toprule
Work & Type & Prec.$^{a}$ & term/w & Accuracy ($\Delta$)$^{b}$ & Time$^{c}$ & Platform$^{d}$ \\
\midrule
\multicolumn{7}{@{}l}{\textit{ResNet-18}} \\
UPoT~\cite{xia2023upot} & QAT & W4A4 & $\le$\,2.0 & 71.1 ($+$0.9) & 15.5\,h & RTX8000$\times$8 \\
STP~\cite{huang2023stp} & QAT & W8A8 & 0.5 & 69.5 ($-$0.3) & -- & RTX2080Ti$\times$8 \\
TQ~\cite{kung2020termquant} & PTQ & W8A8 & 1.5 & 69.6 ($-$0.2) & \textit{$\sim$min} & GTX1080Ti$\times$1 \\
\textbf{\method{}} & \textbf{PTQ} & \textbf{W8A8} & \textbf{0.625} & \textbf{69.1 ($-$0.7)} & \textbf{33\,s} & \textbf{RTX4090$\times$1} \\
\midrule
\multicolumn{7}{@{}l}{\textit{ResNet-50}} \\
UPoT~\cite{xia2023upot} & QAT & W4A4 & $\le$\,2.0 & 76.8 ($+$0.7) & -- & RTX8000$\times$8 \\
STP~\cite{huang2023stp} & QAT & W8A8 & 0.5 & 76.1 ($-$0.1) & -- & RTX2080Ti$\times$8 \\
Bit-Balance~\cite{sun2024bitbalance} & QAT & W8A8 & $\le$\,4.7 & 74.6 ($-$1.5) & -- & -- \\
\textbf{\method{}} & \textbf{PTQ} & \textbf{W8A8} & \textbf{0.625} & \textbf{75.4 ($-$0.7)} & \textbf{76\,s} & \textbf{RTX4090$\times$1} \\
\midrule
\multicolumn{7}{@{}l}{\textit{MobileNetV2}} \\
UPoT~\cite{xia2023upot} & QAT & W4A4 & $\le$\,2.0 & 70.3 ($-$1.6) & 15.5\,h & RTX8000$\times$8 \\
STP~\cite{huang2023stp} & QAT & W8A8 & 1.0 & 71.0 ($-$0.9) & -- & RTX2080Ti$\times$8 \\
TQ~\cite{kung2020termquant} & PTQ & W8A8 & 2.25 & 71.7 ($-$0.2) & \textit{$\sim$min} & GTX1080Ti$\times$1 \\
\textbf{\method{}} & \textbf{PTQ} & \textbf{W8A8} & \textbf{1.0} & \textbf{71.3 ($-$0.8)} & \textbf{127\,s} & \textbf{RTX4090$\times$1} \\
\midrule
\multicolumn{7}{@{}l}{\textit{DeiT-S}} \\
HSTLQ~\cite{jeong2026hstlq} & QAT & W3A8 & 1.5 & 78.6 ($-$1.3) & \textit{$\sim$175\,h} & RTX3090$\times$4 \\
BSViT~\cite{wang2024bsvit} & PTQ & W8A8 & $\le$\,3.0 & 79.6 ($-$0.2) & -- & -- \\
\textbf{\method{}} & \textbf{PTQ} & \textbf{W8A8} & \textbf{1.0} & \textbf{79.3 ($-$0.6)} & \textbf{76\,s} & \textbf{RTX4090$\times$1} \\
\bottomrule
\end{tabular*}
\par\smallskip
\noindent\begin{minipage}{\columnwidth}
\scriptsize\raggedright
$^{a}$ W$x$A$y$: $x$-bit weights, $y$-bit activations.\par
$^{b}$ Top-1 accuracy in \%; $\Delta$ against each work's FP32 baseline in pp.\par
$^{c}$ Italics: derived from the source's reported values (TQ~\cite{kung2020termquant}: one ImageNet validation pass; HSTLQ~\cite{jeong2026hstlq}: 350 epochs at 30\,min/epoch).\par
$^{d}$ NVIDIA GPU model $\times$ number of GPUs.\par
\end{minipage}
\end{table}

\subsubsection{Budget Sweep}
The term budget $B$ governs the trade-off between accuracy and bit-serial operation count. Fig.~\ref{fig:accuracy} shows the accuracy change relative to FP32 as $B$ varies from 6 to 32 for 16-weight groups across eight networks. Larger ImageNet models (ResNet-18, DenseNet-121, ConvNeXt-T, and ViT-B/16) stay within 1\,pp of FP32 at $B=10$ (0.625 terms per weight), whereas the more compact DeiT-S and MobileNetV2 require $B=14$ and $B=16$, respectively. On CIFAR-10, even smaller budgets suffice, with ResNet-20 within 1\,pp at $B=8$ and VGG-16 at $B=6$. Reducing $B$ below these levels leaves too few terms to preserve dominant weights, causing severe accuracy loss such as 29.5\,pp on DeiT-S and 48.2\,pp on MobileNetV2 at $B=6$. Overall, \method{} stays within 1\,pp of FP32 with minimum budgets of $B=6$ to $16$, allowing each network to run at the smallest budget that meets its accuracy target.

\subsubsection{Step Ablation}
Table~\ref{tab:ablation_wide} evaluates the incremental contribution of the three steps of \method{} from Sec.~\ref{sec:ba-allotment-procedure}: initialization, refinement, and compensation. As a baseline under the same group budgets, we include magnitude selection, which keeps the largest terms per group as adopted in TQ~\cite{kung2020termquant}. Initialization provides the largest gain, raising accuracy over magnitude selection by up to 4.1\,pp. Among the subsequent steps at $B=12$, compensation adds 1.5\,pp on MobileNetV2 and 0.6\,pp on DeiT-S, whereas refinement adds 0.9\,pp on MobileNetV2. Combining all three steps, full \method{} improves accuracy over magnitude selection by 1.3 to 6.3\,pp at $B=12$ and 0.5 to 2.6\,pp at $B=16$.

\begin{figure*}[!t]
\centering
\includegraphics[width=\textwidth]{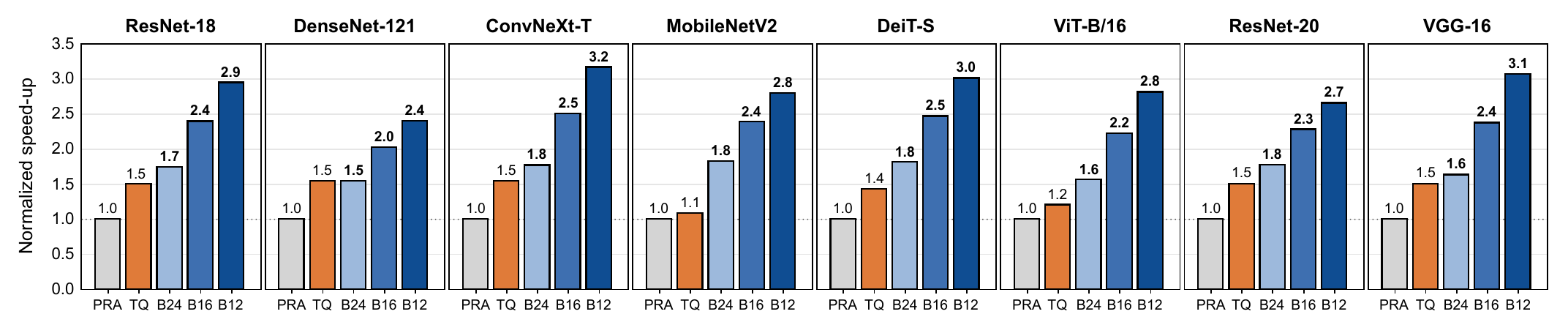}
\caption{Speed-up of \method{} ($G=16$; $B=24$, 16, and 12) and TQ~\cite{kung2020termquant}, normalized to per-group weight-serial Pragmatic (PRA)~\cite{albericio2017pragmatic}.}
\label{fig:perf}
\end{figure*}

\subsubsection{Calibration Time}
Table~\ref{tab:compare_cost} compares the quantization time of \method{} with that of state-of-the-art term-based methods. Some \ac{QAT} methods even exceed their FP32 baselines, but they must retrain the network and tune its hyperparameters, which takes hours to days of GPU time. UPoT~\cite{xia2023upot} needs 15.5\,h each on eight RTX8000 GPUs for ResNet-18 and MobileNetV2, and HSTLQ~\cite{jeong2026hstlq} about 175\,h on four RTX3090 GPUs for DeiT-S. On a single RTX4090 GPU, \method{} quantizes ResNet-18 in 33\,s (0.7\,pp loss), DeiT-S in 76\,s (0.6\,pp loss), and MobileNetV2 in 127\,s (0.8\,pp loss).

Compared with other \ac{PTQ} methods, \method{} needs a smaller term budget. On ResNet-18, it reaches 69.1\% at 0.625 terms per weight and 69.6\% at 1.0, whereas TQ~\cite{kung2020termquant}, with a comparable quantization time, needs 1.5 terms per weight to reach 69.6\%. On DeiT-S, \method{} reaches 79.3\% at 1.0 terms per weight, while BSViT~\cite{wang2024bsvit} needs up to 3.0 to reach 79.6\%.

\begin{figure}[!t]
\centering
\includegraphics[width=\columnwidth]{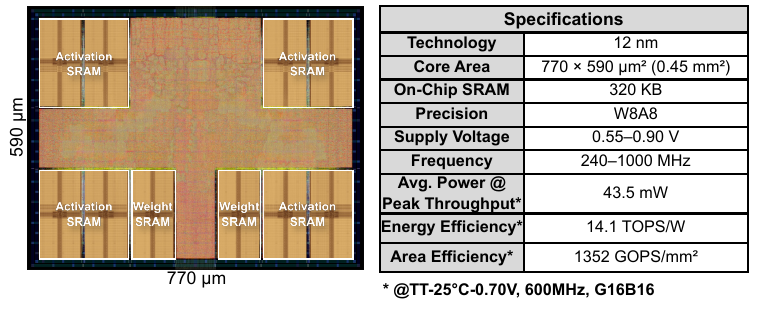}
\caption{Post-layout diagram of the \method{} accelerator (left) and its specifications (right).}
\label{fig:post-layout}
\end{figure}

\subsection{Hardware Evaluation}
\label{sec:eval:hardware}

Fig.~\ref{fig:post-layout} shows the post-layout implementation of the \method{} accelerator. The accelerator consists of a $16\times32$ array of 512 bit-serial \acp{PE}, 8 activation SRAM macros and 2 weight SRAM macros of 32\,KB each, 320\,KB in total. The core area is 0.45\,mm$^2$. Completing the $G$ \ac{MAC} operations of a group in $B$ cycles makes throughput proportional to $G/B$. At $G=16$ and $B=16$, the accelerator runs at 600\,MHz and 0.70\,V with an average power of 43.5\,mW, achieving a peak performance of 614.4\,GOPS, an energy efficiency of 14.1\,TOPS/W, and an area efficiency of 1352\,GOPS/mm$^2$.

\subsubsection{Performance Analysis}
Fig.~\ref{fig:perf} compares the speed-up of \method{} with Pragmatic (PRA)~\cite{albericio2017pragmatic} and TQ~\cite{kung2020termquant} across the eight networks. PRA performs weight-serial processing with zero-bit skipping, keeping all non-zero terms. Under the same INT8 quantization and group-budget scheme, TQ prunes terms by magnitude, whereas \method{} allots terms to minimize output error. All execution cycles are evaluated on the same \method{} accelerator, with speed-up normalized to PRA.

\begin{figure}[!t]
\centering
\includegraphics[width=\columnwidth]{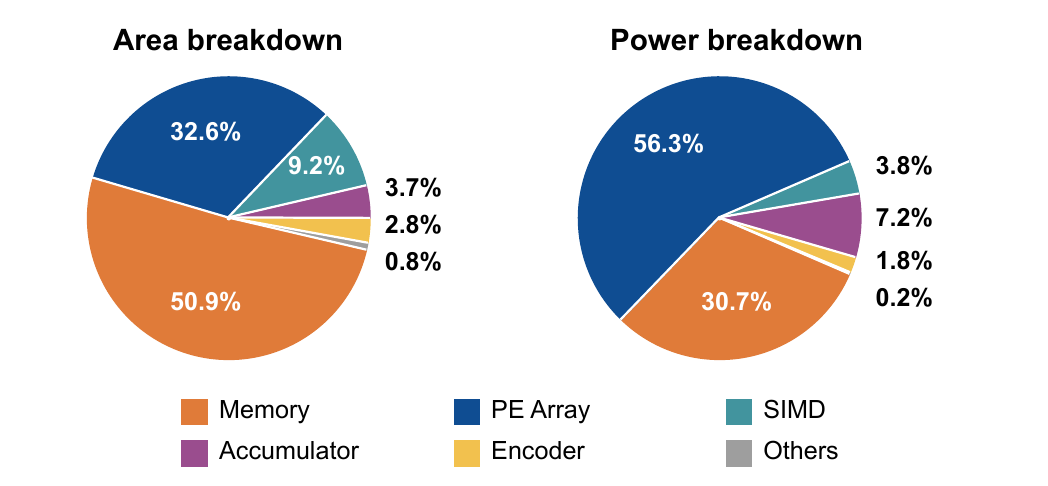}
\caption{Area (left) and power (right) breakdown of the \method{} accelerator.}
\label{fig:breakdown}
\end{figure}

In PRA, each group waits for the row with the most terms. TQ needs a larger budget to maintain accuracy, reaching 1.1$\times$ to 1.5$\times$ speed-up. \method{} preserves accuracy at smaller budgets, and its speed-up rises as the budget falls: 1.5$\times$ to 1.8$\times$ at $B=24$, 2.0$\times$ to 2.5$\times$ at $B=16$, and 2.4$\times$ to 3.2$\times$ at $B=12$. At $B=12$, however, compact networks such as MobileNetV2 and DeiT-S exceed the 1\,pp loss limit, as too few terms remain to represent their weights. In Fig.~\ref{fig:perf}, the smallest budget within 1\,pp of FP32 is $B=16$ for MobileNetV2 and DeiT-S and $B=12$ for the other six networks, yielding speed-ups of 2.4$\times$ to 3.2$\times$. ResNet-18 ($B=10$ on ImageNet) and VGG-16 ($B=6$ on CIFAR-10) stay within 1\,pp at even smaller budgets, leaving room for further speed-up.

\begin{table*}[!t]
\centering
\caption{Comparison with state-of-the-art bit-serial accelerators.}
\label{tab:compare_post}
\footnotesize
\providecommand{\thickhline}{\noalign{\global\arrayrulewidth=1pt}\hline\noalign{\global\arrayrulewidth=0.4pt}}
\providecommand{\tc}[1]{\begin{tabular}{@{}c@{}}#1\end{tabular}}
\setlength{\tabcolsep}{3pt}
\renewcommand{\arraystretch}{1.2}
\begin{tabular*}{\textwidth}{@{\extracolsep{\fill}}>{\bfseries}c|cccccc|c@{}}
\thickhline
 & \tc{\textbf{TCAD'23}\\\textbf{\cite{huang2023stp}}} & \tc{\textbf{TC'24}\\\textbf{\cite{sun2024bitbalance}}} & \tc{\textbf{HPCA'24}\\\textbf{\cite{shi2024bitwave}}} & \tc{\textbf{TCAS-I'24}\\\textbf{\cite{wang2024bsvit}}} & \tc{\textbf{TCAS-I'25}\\\textbf{\cite{zhao2025boostvit}}} & \tc{\textbf{TCAD'26}\\\textbf{\cite{jeong2026hstlq}}} & \tc{\textbf{This work}$^{a}$\\\textbf{\method{}}} \\
\hline
Technology & 28 nm & 65 nm & 16 nm & 65 nm & 45 nm & 28 nm & 12 nm \\
\hline
Evaluation & Synthesis & Post-Layout & Synthesis & Synthesis & Synthesis & Post-Layout & Post-Layout \\
\hline
W/A Precision (bit) & 8/8 & 8/8 & 8/8 & 8/8, 8/4 & 8/8 & 3/8 & 8/8 \\
\hline
Accuracy Loss$^{b}$ & \tc{$\leq$\,1.2 pp\\(QAT)} & \tc{1.5 pp\\(QAT)} & \tc{$\leq$\,1.0 pp\\(PTQ)} & \tc{$<$\,1.0 pp\\(PTQ)} & \tc{$\leq$\,1.5 pp\\(QAT)} & \tc{$<$\,1.8 pp\\(QAT)} & \tc{$\leq$\,1.0 pp\\(PTQ)} \\
\hline
Supply Voltage (V) & 0.90 & -- & 0.80 & 1.08 & 1.00 & 0.90 & 0.70 \\
\hline
Frequency (MHz) & 1000 & 1000 & 250 & 300 & 500 & 200 & 600 \\
\hline
\#PE & 256 & 1024 & 512 & 256 & 256 & 1024+256 & 512 \\
\hline
On-Chip SRAM (KB) & 1040 & 176 & 512 & 125 & 300 & 87 & 320 \\
\hline
Power (mW) & -- & 1130.0 & 17.6 & \textit{165.8}$^{c}$ & 785.0 & 86.0 & 43.5 \\
\hline
Area (mm$^2$) & 2.69 & 7.34 & 1.14 & 5.53 & 4.06 & 0.72 & 0.45 \\
\hline
Peak Perf. (GOPS) & -- & 2048.0 & 215.6 & 570.0 & 2048.0 & 819.2 & 614.4 \\
\hline
\tc{Energy Efficiency$^{d}$\\(TOPS/W)} & -- & \tc{\textit{1.8} @\\1000\,MHz} & \tc{12.2 @\\0.80\,V, 250\,MHz} & \tc{3.4 @\\1.08\,V, 300\,MHz} & \tc{2.6 @\\1.00\,V, 500\,MHz} & \tc{9.5 @\\0.90\,V, 200\,MHz} & \tc{14.1 @\\0.70\,V, 600\,MHz} \\
\hline
\tc{Area Efficiency$^{d}$\\(GOPS/mm$^2$)} & -- & \textit{279} & \textit{189} & \textit{103} & \textit{504} & 1135 & 1352 \\
\hline
\tc{Nonlinear\\Support} & ReLU & -- & -- & \tc{Softmax,\\LN, GELU} & \tc{Softmax,\\LN, GELU} & \tc{Off-chip\\(host CPU)} & \tc{Softmax, LN, Sigmoid,\\ReLU/GELU/SiLU} \\
\thickhline
\end{tabular*}
\par\smallskip
\noindent\begin{minipage}{\textwidth}
\scriptsize\raggedright
$^{a}$ Accuracy and performance at G16B16 (group size $G=16$, term budget $B=16$), where each \ac{PE} completes $G/B=1$ \ac{MAC} per cycle.\par
$^{b}$ ImageNet top-1 accuracy loss against the FP32 baseline in percentage points (pp).\par
$^{c}$ Inferred from the reported throughput and energy efficiency. \textit{Power = Peak Perf. / Energy Efficiency}.\par
$^{d}$ Italics: derived from the source's reported values. \textit{Energy Efficiency = Peak Perf. / Power}; \textit{Area Efficiency = Peak Perf. / Area}.\par
\end{minipage}
\end{table*}

\subsubsection{Area Breakdown}
Fig.~\ref{fig:breakdown} (left) splits the area by block. Memory dominates at 50.9\%, with 256\,KB of activation and 64\,KB of weight memory. Each multiplier-free \ac{PE} consists only of shifters, a negator, multiplexers, an adder, and a register, so the \ac{PE} array takes 32.6\%. Although the \ac{SIMD} engine contains multipliers, its 16 lanes take only 9.2\%. Other blocks, including the global accumulators, term encoder, and control logic, take the remaining 7.3\%.

\subsubsection{Power Breakdown}
Fig.~\ref{fig:breakdown} (right) splits the power likewise. The memory, at 50.9\% of the area, draws only 30.7\% of the power, whereas the \ac{PE} array, at 32.6\%, draws 56.3\%. The dataflow of Sec.~\ref{sec:hw:dataflow} keeps SRAM traffic far below \ac{PE} activity, as each term byte is broadcast along its row and each activation group is read once every $B$ cycles. The SRAMs, global accumulators, \ac{SIMD} engine, and term encoder are clock-gated when idle, leaving the \ac{PE} array dominant.

\subsection{Comparison with State-of-the-Art Bit-Serial Accelerators}
Table~\ref{tab:compare_post} compares this work with state-of-the-art bit-serial accelerators. Our metrics, like those of~\cite{sun2024bitbalance,jeong2026hstlq}, are from post-layout evaluation, while the other four designs report synthesis results only. With 8-bit weights and activations and \ac{PTQ}, our design stays within 1\,pp of FP32 on ImageNet at $B=16$, similar to~\cite{shi2024bitwave,wang2024bsvit}.

The signoff frequency of this work ranges from 240 to 1000\,MHz over a 0.55 to 0.90\,V supply. We report the 0.70\,V, 600\,MHz point, which balances energy and area efficiency. There, our design delivers 2.8$\times$ the peak performance of~\cite{shi2024bitwave} with the same \ac{PE} count, whereas the 2048.0\,GOPS designs in~\cite{sun2024bitbalance,zhao2025boostvit} draw 18$\times$ to 26$\times$ our power.

Our energy efficiency of 14.1\,TOPS/W is the highest in the table and 1.2$\times$ that of~\cite{shi2024bitwave}, whose synthesis results exclude the clock tree and routing. Our area efficiency of 1352\,GOPS/mm$^2$ is also the highest, 7.2$\times$ that of~\cite{shi2024bitwave}. The design in~\cite{jeong2026hstlq} reaches 1135\,GOPS/mm$^2$ but offloads its nonlinear layers to a host CPU, whereas ours computes them on chip.
\section{Conclusion}
\label{sec:conclusion}

\method{} is an algorithm-hardware co-design that balances bit-serial \ac{PE} array workloads with a group-shared term budget. Using only forward passes without retraining, it allots terms to minimize layer output error and completes in minutes per network. Across eight networks, it speeds up zero-bit-skipping execution by 2.4$\times$ to 3.2$\times$ with at most 1\,pp accuracy loss. In 12\,nm FinFET post-layout evaluation, \method{}  reaches 14.1\,TOPS/W and 1352\,GOPS/mm$^2$, 1.2$\times$ to 7.8$\times$ and 1.2$\times$ to 13.1$\times$ those of state-of-the-art bit-serial accelerators, respectively.

\section*{Acknowledgment}
This work was supported partially by the Dutch Research Council (NWO) under the Talent Programme Veni 2023 (AES), Grant No.~21132 (Energy-Efficient Real-Time Edge Intelligence for Wearable Healthcare Devices). The authors thank GlobalFoundries for providing the 12LP+ PDK via the GF12+ University Partnership Programme. During manuscript preparation, the authors used Gemini and Claude for language polishing and readability improvements. The authors reviewed all edits and assume full responsibility for the final content.

\bibliographystyle{IEEEtran}
\bibliography{IEEEabrv,references}

\begin{thebibliography}{10}
\providecommand{\url}[1]{#1}
\csname url@samestyle\endcsname
\providecommand{\newblock}{\relax}
\providecommand{\bibinfo}[2]{#2}
\providecommand{\BIBentrySTDinterwordspacing}{\spaceskip=0pt\relax}
\providecommand{\BIBentryALTinterwordstretchfactor}{4}
\providecommand{\BIBentryALTinterwordspacing}{\spaceskip=\fontdimen2\font plus
\BIBentryALTinterwordstretchfactor\fontdimen3\font minus \fontdimen4\font\relax}
\providecommand{\BIBforeignlanguage}[2]{{%
\expandafter\ifx\csname l@#1\endcsname\relax
\typeout{** WARNING: IEEEtran.bst: No hyphenation pattern has been}%
\typeout{** loaded for the language `#1'. Using the pattern for}%
\typeout{** the default language instead.}%
\else
\language=\csname l@#1\endcsname
\fi
#2}}
\providecommand{\BIBdecl}{\relax}
\BIBdecl

\bibitem{he2016resnet}
K.~He, X.~Zhang, S.~Ren, and J.~Sun, ``Deep residual learning for image recognition,'' in \emph{Proc. IEEE Conf. Comput. Vis. Pattern Recognit. (CVPR)}, 2016, pp. 770--778.

\bibitem{liu2022convnext}
Z.~Liu, H.~Mao, C.-Y. Wu, C.~Feichtenhofer, T.~Darrell, and S.~Xie, ``A {ConvNet} for the 2020s,'' in \emph{Proc. IEEE/CVF Conf. Comput. Vis. Pattern Recognit. (CVPR)}, 2022, pp. 11\,966--11\,976.

\bibitem{dosovitskiy2021vit}
A.~Dosovitskiy \emph{et~al.}, ``An image is worth 16$\times$16 words: Transformers for image recognition at scale,'' in \emph{Proc. Int. Conf. Learn. Represent. (ICLR)}, 2021.

\bibitem{touvron2021deit}
H.~Touvron, M.~Cord, M.~Douze, F.~Massa, A.~Sablayrolles, and H.~J{\'e}gou, ``Training data-efficient image transformers \& distillation through attention,'' in \emph{Proc. Int. Conf. Mach. Learn. (ICML)}, vol. 139, 2021, pp. 10\,347--10\,357.

\bibitem{shi2024bitwave}
M.~Shi, V.~Jain, A.~Joseph, M.~Meijer, and M.~Verhelst, ``{BitWave}: Exploiting column-based bit-level sparsity for deep learning acceleration,'' in \emph{Proc. IEEE Int. Symp. High-Perform. Comput. Archit. (HPCA)}, 2024, pp. 732--746.

\bibitem{wang2024bsvit}
G.~Wang, S.~Cai, W.~Li, D.~Lyu, and G.~He, ``{BSViT}: A bit-serial vision transformer accelerator exploiting dynamic patch and weight bit-group quantization,'' \emph{{IEEE} Trans. Circuits Syst. {I}, Reg. Papers}, vol.~71, no.~9, pp. 4064--4077, Sep. 2024.

\bibitem{jeong2026hstlq}
I.~Jeong, K.~Kim, J.~Oh, S.~Jeong, D.~Jeon, and H.-J. Lee, ``Area-efficient hardware acceleration for log-quantized matrix multiplication with hardware-friendly log quantization,'' \emph{{IEEE} Trans. Comput.-Aided Design Integr. Circuits Syst.}, vol.~45, no.~11, pp. 6378--6391, Nov. 2026.

\bibitem{kung2020termquant}
H.~T. Kung, B.~McDanel, and S.~Q. Zhang, ``Term quantization: Furthering quantization at run time,'' in \emph{Proc. Int. Conf. High Perform. Comput., Netw., Storage Anal. (SC)}, 2020, pp. 1--16.

\bibitem{yao2021hawqv3}
Z.~Yao \emph{et~al.}, ``{HAWQ-V3}: Dyadic neural network quantization,'' in \emph{Proc. Int. Conf. Mach. Learn. (ICML)}, vol. 139, 2021, pp. 11\,875--11\,886.

\bibitem{judd2016stripes}
P.~Judd, J.~Albericio, T.~Hetherington, T.~M. Aamodt, and A.~Moshovos, ``Stripes: Bit-serial deep neural network computing,'' in \emph{Proc. 49th Annu. IEEE/ACM Int. Symp. Microarchitecture (MICRO)}, 2016, pp. 1--12.

\bibitem{albericio2017pragmatic}
J.~Albericio \emph{et~al.}, ``{Bit-Pragmatic} deep neural network computing,'' in \emph{Proc. 50th Annu. IEEE/ACM Int. Symp. Microarchitecture (MICRO)}, 2017, pp. 382--394.

\bibitem{li2022bitcluster}
A.~Li \emph{et~al.}, ``{BitCluster}: Fine-grained weight quantization for load-balanced bit-serial neural network accelerators,'' \emph{{IEEE} Trans. Comput.-Aided Design Integr. Circuits Syst.}, vol.~41, no.~11, pp. 4747--4757, Nov. 2022.

\bibitem{sun2024bitbalance}
W.~Sun, Z.~Zou, D.~Liu, W.~Sun, S.~Chen, and Y.~Kang, ``{Bit-Balance}: Model-hardware codesign for accelerating {NNs} by exploiting bit-level sparsity,'' \emph{{IEEE} Trans. Comput.}, vol.~73, no.~1, pp. 152--163, Jan. 2024.

\bibitem{chen2024bbs}
Y.~Chen, J.~Meng, J.-S. Seo, and M.~S. Abdelfattah, ``{BBS}: Bi-directional bit-level sparsity for deep learning acceleration,'' in \emph{Proc. 57th Annu. IEEE/ACM Int. Symp. Microarchitecture (MICRO)}, 2024, pp. 551--564.

\bibitem{huang2023stp}
K.~Huang \emph{et~al.}, ``Structured term pruning for computational efficient neural networks inference,'' \emph{{IEEE} Trans. Comput.-Aided Design Integr. Circuits Syst.}, vol.~42, no.~1, pp. 190--203, Jan. 2023.

\bibitem{sharify2019laconic}
S.~Sharify \emph{et~al.}, ``Laconic deep learning inference acceleration,'' in \emph{Proc. ACM/IEEE 46th Annu. Int. Symp. Comput. Archit. (ISCA)}, 2019, pp. 304--317.

\bibitem{lu2021bitlet}
H.~Lu \emph{et~al.}, ``Distilling bit-level sparsity parallelism for general purpose deep learning acceleration,'' in \emph{Proc. 54th Annu. IEEE/ACM Int. Symp. Microarchitecture (MICRO)}, 2021, pp. 963--976.

\bibitem{ling2025adaspro}
J.~Ling \emph{et~al.}, ``An efficient bit-sparse {DNN} accelerator exploiting adaptive bit-serial computations,'' \emph{{IEEE} Trans. Comput.-Aided Design Integr. Circuits Syst.}, vol.~44, no.~11, pp. 4249--4262, Nov. 2025.

\bibitem{li2026bitfair}
A.~Li and C.~Gao, ``{BitFair}: A 12nm bit-serial {CNN} accelerator with learnable early termination and adaptive bit ordering for ultra-low-power {XR} vision,'' \emph{{IEEE} J. Emerg. Sel. Topics Circuits Syst.}, 2026, early access.

\bibitem{wang2026bsdit}
G.~Wang, S.~Cai, Z.~Li, and G.~He, ``{BSDiT}: Bit-serial diffusion transformer acceleration with dynamic rotating and adaptive step quantization,'' \emph{{IEEE} Trans. Comput.-Aided Design Integr. Circuits Syst.}, vol.~45, no.~11, pp. 6262--6275, Nov. 2026.

\bibitem{delmaslascorz2019bittactical}
A.~Delmas~Lascorz \emph{et~al.}, ``{Bit-Tactical}: A software/hardware approach to exploiting value and bit sparsity in neural networks,'' in \emph{Proc. 24th Int. Conf. Archit. Support Program. Lang. Oper. Syst. (ASPLOS)}, 2019, pp. 749--763.

\bibitem{manjunath2026brim}
V.~Manjunath, R.~Yin, D.~Lee, A.~Ghosh, and P.~Panda, ``{BRIM}: Workload-balanced dual-sided bit-serial sparse inference accelerator,'' in \emph{Proc. IEEE/ACM Int. Conf. Comput.-Aided Design (ICCAD)}, 2026, to be published.

\bibitem{ahn2022dwp}
B.~Ahn and T.~Kim, ``Deeper weight pruning without accuracy loss in deep neural networks: Signed-digit representation-based approach,'' \emph{{IEEE} Trans. Comput.-Aided Design Integr. Circuits Syst.}, vol.~41, no.~3, pp. 656--668, Mar. 2022.

\bibitem{zhao2023bitpruner}
X.~Zhao, Y.~Wang, C.~Liu, C.~Shi, K.~Tu, and L.~Zhang, ``Network pruning for bit-serial accelerators,'' \emph{{IEEE} Trans. Comput.-Aided Design Integr. Circuits Syst.}, vol.~42, no.~5, pp. 1597--1609, May 2023.

\bibitem{wang2025bitpattern}
G.~Wang \emph{et~al.}, ``{BitPattern}: Enabling efficient bit-serial acceleration of deep neural networks through bit-pattern pruning,'' in \emph{Proc. 62nd ACM/IEEE Design Autom. Conf. (DAC)}, 2025, pp. 1--7.

\bibitem{ling2025sbq}
J.~Ling \emph{et~al.}, ``{SBQ}: Exploiting significant bits for efficient and accurate post-training {DNN} quantization,'' in \emph{Proc. Design, Autom. Test Eur. Conf. Exhib. (DATE)}, 2025, pp. 1--7.

\bibitem{li2020apot}
Y.~Li, X.~Dong, and W.~Wang, ``Additive powers-of-two quantization: An efficient non-uniform discretization for neural networks,'' in \emph{Proc. Int. Conf. Learn. Represent. (ICLR)}, 2020.

\bibitem{xia2023upot}
T.~Xia \emph{et~al.}, ``An energy-and-area-efficient {CNN} accelerator for universal powers-of-two quantization,'' \emph{{IEEE} Trans. Circuits Syst. {I}, Reg. Papers}, vol.~70, no.~3, pp. 1242--1255, Mar. 2023.

\bibitem{hassibi1993obs}
B.~Hassibi, D.~G. Stork, and G.~J. Wolff, ``Optimal brain surgeon and general network pruning,'' in \emph{Proc. IEEE Int. Conf. Neural Netw. (ICNN)}, vol.~1, 1993, pp. 293--299.

\bibitem{nagel2020adaround}
M.~Nagel, R.~A. Amjad, M.~van Baalen, C.~Louizos, and T.~Blankevoort, ``Up or down? {A}daptive rounding for post-training quantization,'' in \emph{Proc. Int. Conf. Mach. Learn. (ICML)}, vol. 119, 2020, pp. 7197--7206.

\bibitem{frantar2022obq}
E.~Frantar and D.~Alistarh, ``Optimal brain compression: A framework for accurate post-training quantization and pruning,'' in \emph{Proc. Adv. Neural Inf. Process. Syst. (NeurIPS)}, vol.~35, 2022, pp. 4475--4488.

\bibitem{frantar2023gptq}
E.~Frantar, S.~Ashkboos, T.~Hoefler, and D.~Alistarh, ``{GPTQ}: Accurate post-training quantization for generative pre-trained transformers,'' in \emph{Proc. Int. Conf. Learn. Represent. (ICLR)}, 2023.

\bibitem{lybrand2021gpfq}
E.~Lybrand and R.~Saab, ``A greedy algorithm for quantizing neural networks,'' \emph{J. Mach. Learn. Res.}, vol.~22, no. 156, pp. 1--38, 2021.

\bibitem{chee2023quip}
J.~Chee, Y.~Cai, V.~Kuleshov, and C.~{De Sa}, ``{QuIP}: 2-bit quantization of large language models with guarantees,'' in \emph{Proc. Adv. Neural Inf. Process. Syst. (NeurIPS)}, vol.~36, 2023, pp. 4396--4429.

\bibitem{krizhevsky2009cifar}
A.~Krizhevsky, ``Learning multiple layers of features from tiny images,'' Univ. Toronto, Toronto, ON, Canada, Tech. Rep., 2009.

\bibitem{deng2009imagenet}
J.~Deng, W.~Dong, R.~Socher, L.-J. Li, K.~Li, and L.~Fei-Fei, ``{ImageNet}: A large-scale hierarchical image database,'' in \emph{Proc. IEEE Conf. Comput. Vis. Pattern Recognit. (CVPR)}, 2009, pp. 248--255.

\bibitem{huang2017densenet}
G.~Huang, Z.~Liu, L.~van~der Maaten, and K.~Q. Weinberger, ``Densely connected convolutional networks,'' in \emph{Proc. IEEE Conf. Comput. Vis. Pattern Recognit. (CVPR)}, 2017, pp. 2261--2269.

\bibitem{simonyan2015vgg}
K.~Simonyan and A.~Zisserman, ``Very deep convolutional networks for large-scale image recognition,'' in \emph{Proc. Int. Conf. Learn. Represent. (ICLR)}, 2015.

\bibitem{sandler2018mobilenetv2}
M.~Sandler, A.~Howard, M.~Zhu, A.~Zhmoginov, and L.-C. Chen, ``{MobileNetV2}: Inverted residuals and linear bottlenecks,'' in \emph{Proc. IEEE/CVF Conf. Comput. Vis. Pattern Recognit. (CVPR)}, 2018, pp. 4510--4520.

\bibitem{paszke2019pytorch}
A.~Paszke \emph{et~al.}, ``{PyTorch}: An imperative style, high-performance deep learning library,'' in \emph{Proc. Adv. Neural Inf. Process. Syst. (NeurIPS)}, vol.~32, 2019, pp. 8024--8035.

\bibitem{wightman2019timm}
\BIBentryALTinterwordspacing
R.~Wightman, ``{PyTorch} image models,'' 2019. [Online]. Available: \url{https://github.com/huggingface/pytorch-image-models}
\BIBentrySTDinterwordspacing

\bibitem{zhao2025boostvit}
S.~Zhao \emph{et~al.}, ``{BoostViT}: Booth-serial skipping and tunable scaling for vision transformers,'' \emph{{IEEE} Trans. Circuits Syst. {I}, Reg. Papers}, vol.~72, no.~11, pp. 6541--6552, Nov. 2025.

\end{thebibliography}
\end{document}